%% file: 0-ms.tex
\documentclass[twocolumn,astrosymb,tighten,twocolappendix]{aastex631}

\usepackage{graphicx}   %
\usepackage{amsmath}    %
\usepackage{amssymb}    %
\usepackage{mathtools}
\usepackage{bm}
\usepackage{booktabs}
\usepackage{placeins}
\usepackage{needspace}
\usepackage{float}

\usepackage[dvipsnames]{xcolor}
\usepackage{hyperref}   %
\usepackage{etoolbox}

\AtBeginEnvironment{figure}{\setlength{\abovecaptionskip}{2pt}}
\AtBeginEnvironment{figure*}{\setlength{\abovecaptionskip}{2pt}}

\AtBeginEnvironment{deluxetable*}{\setlength{\belowdeluxetableskip}{-18pt}}

\makeatletter
\patchcmd{\enddeluxetable}{\null}{}{}{\ClassWarning{aastex631}{table spacing not patched}}
\expandafter\patchcmd\csname enddeluxetable*\endcsname{\null}{}{}{\ClassWarning{aastex631}{table spacing not patched}}
\long\def\ltx@foottext#1#2{%
 \begingroup
\expandafter\ltx@make@current@footnote\expandafter{\@mpfn}{#1}%
\@footnotetext{\vtop{\iftwocolstyle\hsize=.5\textwidth
\advance\hsize-29pt
\fi #2\vskip2pt}}%
 \endgroup
}
\makeatother

\newcommand{\dd}{\mathrm{d}}
\newcommand{\avg}[1]{\langle #1\rangle}
\newcommand{\kh}{\hat\kappa}
\newcommand{\khl}{\hat\kappa_\lambda}
\newcommand{\teff}{\tau^{\rm eff}}
\newcommand{\fillnum}[1]{[RERUN]}
\newcommand{\fu}{f_{\rm u}}
\newcommand{\fC}{f_{\rm C}}
\newcommand{\Lap}{\mathcal{L}}

\newcommand{\coderepo}{\url{https://github.com/suchethac/laplace-dust}}
\newcommand{\explorerurl}{\url{https://suchethacooray.com/laplace-dust-explorer}}
\newcommand{\unmarkedfootnote}[1]{\begingroup\renewcommand{\thefootnote}{\hskip-12pt}\footnotetext{#1}\endgroup}

\received{}
\revised{}
\accepted{}
\submitjournal{ApJ}
\shorttitle{A Laplace-Transform Formulation of Galaxy Dust Attenuation}
\shortauthors{Cooray}

\begin{document}

\title{A Laplace-Transform Formulation of Galaxy Dust Attenuation: Closed-Form Star--Dust Geometry Effects for Fast SED Modeling and Inference}

\correspondingauthor{Suchetha Cooray}
\email{cooray@astr.tohoku.ac.jp}

\author[0000-0002-9217-1696]{Suchetha Cooray}
\affiliation{Astronomical Institute, Tohoku University, 6-3 Aramaki, Aoba-ku, Sendai 980-8578, Japan}

\begin{abstract}
\noindent
The dust attenuation curve of a galaxy is determined by the extinction curve, the stellar age distribution, and the star--dust geometry.
Here we propose a general formulation that calculates galaxy dust attenuation from these physical ingredients without radiative transfer simulations. Scattering is treated as an effective absorption.
Under the formulation, the transmitted fraction of light from stars of each age is the Laplace transform of the distribution of dust optical depths. 
The Laplace transform has a closed form for foreground screens, mixtures, Poisson clumps, and binned optical depth distributions.
We show that for a fixed extinction curve, the star--dust geometry alone produces a diversity of attenuation curves, as seen in radiative transfer simulations.
With the dust columns of TNG50 galaxies and no free parameters, the Laplace formulation reproduces the radiative-transfer attenuation curves in tens of milliseconds, with an rms of 0.11\,mag from the UV to the near-infrared.
In the optical and near-infrared, the rms is 0.09\,mag.
A single fiducial star--dust geometry model, with a parameterization motivated by simulations and calibrated on observations, reproduces the main observed trends of dust attenuation at both $z\sim0$ and $z\sim1$.
With precomputed stellar light, the dust attenuation calculation takes about 0.1\,ms for 12-band photometry and 2\,ms for a spectrum at $R=1000$.
This makes galaxy dust attenuation from an extinction curve and star--dust geometry priors computable on the fly with gradients during SED inference.

\end{abstract}


\unmarkedfootnote{A code implementation of the Laplace transform formulation is available in the \texttt{laplace-dust} repository (\coderepo). To build intuition, the reader can use the Laplace Dust Explorer (\explorerurl), an interactive tool with the key figures and further visualizations.}

\input{1-introduction.tex}

\input{2-formulation.tex}

\input{3-rt-tests.tex}

\input{4-fiducial.tex}

\input{5-calibration.tex}

\input{6-populations.tex}

\input{7-inference.tex}

\input{8-discussion.tex}

\input{9-conclusions.tex}

\begin{acknowledgments}

The author thanks all the colleagues who through various interactions helped spawn the idea and shape the contents of this paper. The author also thanks Grant Sanderson for the 3Blue1Brown video series on the Laplace transform, in particular ``But what is a Laplace Transform?'', which was useful for building intuition.

Generative AI (Claude, Anthropic; Gemini, Google; Codex, OpenAI) was used to assist with literature search, code development, consistency checks, and drafting and editing the text. The author reviewed all content and takes full responsibility for what is presented in this paper.

\end{acknowledgments}

\software{NumPy \citep{Harris_2020}, SciPy \citep{Virtanen_2020}, Matplotlib \citep{Hunter_2007}, Astropy \citep{Astropycollaboration_2013,Astropycollaboration_2018,Astropycollaboration_2022}, JAX \citep{Bradbury_2021}, BlackJAX \citep{Cabezas_2024}, h5py \citep{Collette_2023}, \textsc{FSPS} \citep{Conroy_2009a,Conroy_2010a}, miepython \url{https://github.com/scottprahl/miepython}, dust\_extinction \citep{Gordon_2024a}, dust\_attenuation \url{https://github.com/karllark/dust_attenuation}, optool \citep{Dominik_2021}, SciencePlots \citep{Garrett_2021}, \textsc{tengri} (in preparation)}

\FloatBarrier
\appendix
\renewcommand{\theHequation}{app.\theequation}
\counterwithin{table}{section}
\counterwithin{figure}{section}
\renewcommand{\thetable}{\thesection\arabic{table}}
\renewcommand{\thefigure}{\thesection\arabic{figure}}
\renewcommand{\theHtable}{app.\thesection.\arabic{table}}
\renewcommand{\theHfigure}{app.\thesection.\arabic{figure}}

\input{99-appendix.tex}

\FloatBarrier
\raggedbottom
\patchcmd{\thebibliography}{\baselineskip=13pt}{\baselineskip=12.6pt}{}{\ClassWarning{aastex631}{reference spacing not patched}}
\patchcmd{\thebibliography}{\baselineskip=13pt}{\baselineskip=12.6pt}{}{\ClassWarning{aastex631}{reference spacing not patched}}
\bibliographystyle{aasjournal}
\bibliography{99-references}

\end{document}

%% file: 1-introduction.tex
\section{Introduction}\label{sec:intro}

Stellar masses, star formation rates (SFRs) and star formation histories (SFHs) of galaxies are inferred from their observed spectral energy distributions (SEDs).
A key modeling ingredient in every SED model is the dust attenuation curve, which describes how much light is lost due to absorption and scattering by interstellar dust grains as a function of wavelength from the ultraviolet (UV) to the optical.
However, the galaxy properties inferred from SEDs depend strongly on the assumed attenuation curve \citep{Salim_2020}, while UV to near-infrared photometry alone constrains the V-band attenuation poorly \citep{Conroy_2013}.
For instance, SED codes applied to the same galaxies agree on the stellar mass to 0.1 dex but differ by $\sim0.3$\,dex in the SFR and by $\sim0.3$\,mag in the V-band attenuation, in part because of the dust assumptions of these codes \citep{Pacifici_2023}.

Let us first consider the effects of dust on the simplest case of light from a single star.
Along a sightline from a star, the transmitted light falls exponentially with the dust optical depth, and the dust grain properties set how the light is lost as a function of wavelength.
This is simply the \textit{extinction curve}.
Extinction includes both the light absorbed and the light scattered out of the sightline.
Extinction curves are measured from stars along individual sightlines \citep{Cardelli_1989,Fitzpatrick_1999,Fitzpatrick_2007}.
Extinction curves vary between sightlines within the Milky Way (MW) \citep{Fitzpatrick_1986,Fitzpatrick_2007}. We also see a diversity of extinction curves across the Local Group.
That diversity appears in the UV slope and in the strength of an absorption feature at 2175\,\AA\ (the UV bump; \citealt{Stecher_1965,Stecher_1965a}).
In the bar of the Small Magellanic Cloud (SMC), for instance, the 2175\,\AA\ bump is much weaker than in the MW \citep{Prevot_1984,Gordon_2003}, while the UV slope is steeper.
From theoretical dust grain models, we know that polycyclic aromatic hydrocarbons (PAHs) and other small carbonaceous dust grains produce the UV bump, small dust grains produce the UV steepening, and larger dust grains set the optical and near-infrared slope \citep[\citealt{Weingartner_2001}, hereafter WD01;][see \citealt{Galliano_2018} for a review]{Draine_2003,Compiegne_2011,Jones_2017,Hensley_2023}.

\begin{figure}[t]
\centering\includegraphics[width=\columnwidth]{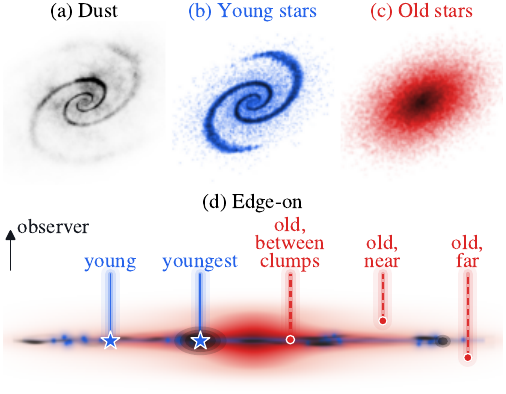}
\caption{%
Schematic of the star--dust geometry of young and old stars in a galaxy.
The top panels show a synthetic spiral seen at an inclination (axis ratio 0.62): (a) its dust, (b) its young stars ($<100$\,Myr), and (c) its old stars ($>1$\,Gyr). (d) An edge-on view: sightlines to young stars cross dust clumps, and those to the youngest stars also cross their birth clouds.
An old star located between dust clumps has only a thin layer of dust on its sightline, while an old star in front of the dust layer has none and an old star behind the dust layer has the whole layer.
The birth-cloud dust columns and their decay with stellar age are illustrative, and are not those of the fiducial model.
}\label{fig:schematic}
\vspace{2ex}
\end{figure}

The \textit{attenuation curve} of a galaxy differs from the extinction curve because the light of an observed galaxy comes from stars of many ages along many sightlines, each with its own dust column (the amount of dust along the sightline), and because light scattered into the line of sight also reaches the observer.
The attenuation curve is therefore determined by three ingredients:
\begin{enumerate}
\item the dust grain properties that determine the extinction curve;
\item the star--dust geometry, which depends on the viewing angle; and
\item the stellar age distribution.
\end{enumerate}
Dust attenuation curves are known to be dependent on the inclination \citep{Chevallard_2013}, as even the same stars will experience different dust columns depending on the viewing angle.
Additionally, stars of different ages in a galaxy usually lie in different places relative to the dust (Figure~\ref{fig:schematic}), and the light from young and old stars therefore experience different amounts of dust. In this sense, the star--dust geometry depends on stellar age.
For instance, the youngest stars are still embedded in their birth clouds, so the UV light they emit is attenuated more than the optical light of older stars \citep{Silva_1998,Charlot_2000,Inoue_2005}.

Galaxy attenuation curves are observationally measured in two ways.
One approach compares galaxies with more and less dust but with similar stellar populations \citep{Calzetti_1994,Calzetti_2000,Wild_2011a,Reddy_2015,Battisti_2016}.
The other approach fits SEDs with stellar population synthesis models \citep{Markov_2025}, often with the infrared luminosity fixing the absorbed light \citep{Buat_2012,Kriek_2013,Salmon_2016,Salim_2018,Battisti_2020}.
We note that both methods assume or model the dust-free SED of each galaxy, so any observed trend with specific SFR (sSFR) or redshift may come from either the SFH or the dust itself.

The measured attenuation curves show a diversity of shapes, ranging from flatter than the \citet{Calzetti_2000} law at $z=7$--9 \citep{Shivaei_2026} to steeper than the SMC extinction curve \citep{Salim_2018}.
However, we see notable trends: the slopes of the attenuation curves become shallower as the attenuation increases \citep{Salmon_2016,Salim_2018,Battisti_2020,Shivaei_2026}, steeper attenuation curves have stronger 2175\,\AA\ bumps \citep{Kriek_2013,Salim_2018}, and both the slope and the bump vary with the sSFR \citep{Kriek_2013}.
In radiative transfer models, the slope of the attenuation curve likewise depends mainly on the attenuation \citep{Chevallard_2013} and on the star--dust geometry \citep{Narayanan_2018a}.
The strength of the bump depends on both the dust grains and the star--dust geometry, and models differ on whether the star--dust geometry alone can remove the bump \citep{Witt_2000,Seon_2016,Narayanan_2018a}.

The empirical dust attenuation parametrizations in SED codes have only a few free parameters for the shape and amplitude of the attenuation curve, since the star--dust geometry of an unresolved galaxy is unknown a priori.
The most common form tilts the \citet{Calzetti_2000} law by a power law of index $\delta$ (steeper for $\delta<0$) and modulates the amplitude of a 2175\,\AA\ bump $E_b$ \citep{Noll_2009,Kriek_2013,Salim_2018}.
In typical SED fits the slope, the bump amplitude, and the V-band attenuation are left as free parameters.
Others add birth-cloud attenuation for young stars \citep{Charlot_2000} or a fraction of unobscured starlight \citep{Lower_2022}, or take other forms \citep[e.g.,][]{Li_2008a}.
The priors on the parameters are often set empirically, without much physical motivation.

Using three-dimensional radiative transfer, we can calculate the dust attenuation consistently from all three ingredients with codes such as \textsc{DIRTY} \citep{Gordon_2001}, \textsc{SUNRISE} \citep{Jonsson_2006a}, \textsc{SKIRT} \citep{Camps_2020}, and \textsc{powderday} \citep{Narayanan_2021}.
However, such a radiative transfer calculation takes minutes to hours per galaxy and is impractical in SED inference, which can evaluate a galaxy's model SED $10^5$--$10^8$ times per galaxy.
Additionally, radiative transfer requires the three-dimensional distribution of stars and dust, which is unknown for an observed galaxy.

Radiative transfer is therefore included in SED inference through libraries precomputed for fixed star--dust geometries \citep{Tuffs_2004,Popescu_2011}, as applied to SED fitting by \citet{Doore_2021}, or through emulators trained on such libraries \citep{Ramnichal_2026}.
These libraries contain a fixed set of star--dust geometries. To infer the extinction curve jointly with the star--dust geometry, we would need to recompute the library or retrain the emulator for every set of dust grain properties.
Another route is to summarize the attenuation curves that radiative transfer produces for simulated galaxies \citep{Narayanan_2018a,Trayford_2020,Sommovigo_2025,Matsumoto_2026} with the same parametric forms, or with new forms found from the simulated attenuation curves by symbolic regression \citep{Sommovigo_2026}.
The parameters of these forms describe the shape of the attenuation curve. 
In all these approaches, the dust grain properties and the star--dust geometry do not go in as separate inferrable quantities.
What SED inference needs is a dust attenuation model that takes the three physical ingredients as inputs and is fast enough to evaluate on the fly.
Such a model lets the extinction curve and the star--dust geometry be inferred jointly, as a physically motivated alternative to the empirical attenuation curves commonly used.

In this work, we present a Laplace transform formulation of dust attenuation that takes the extinction curve, the distribution of dust optical depths toward the stars of each age (the dust column distribution), and the stellar age distribution as separate inputs to calculate the attenuation curve.
For specific geometries, such as discrete clouds and turbulent screens, the transmission has been calculated by averaging over dust columns \citep{Natta_1984,Charlot_2000,Fischera_2005}. The dependence of the attenuation on stellar age has also been included in galaxy models \citep{Silva_1998,Inoue_2005,Panuzzo_2007a}.
Outside astrophysics, the same average over columns is used in atmospheric radiative transfer and transport theory, both for a gamma distribution of optical depths \citep{Barker_1996,Davis_2014} and as the Laplace transform of an absorber distribution ($k$-distributions; \citealt{Lacis_1991}).
To our knowledge, this is the first galaxy dust attenuation formulation to express the transmission at each stellar age as the Laplace transform of an arbitrary dust column distribution.
We also combine these column distributions with a physical dust grain model and a scattering index.
The infrared luminosity is calculated from the same dust column distributions using energy balance. The gradients with respect to the dust parameters are exact.
The fiducial model built on this formulation, which we call the Laplace dust model, computes the attenuation curve on the fly during SED inference.

This paper is organized as follows.
Section~\ref{sec:formalism} presents the Laplace transform formulation, together with the infrared luminosity and the relation between the infrared excess (IRX) and the UV slope $\beta_{\rm UV}$ that follow from this formulation.
Section~\ref{sec:atlas} tests the formulation against radiative transfer simulations.
Section~\ref{sec:fiducial} describes the fiducial model built on the formulation, and Section~\ref{sec:calibration} fits the fiducial model to observed attenuation relations at $z\sim0$ and $z\sim1$.
Section~\ref{sec:populations} applies the formulation to the attenuation curves of galaxy populations.
Section~\ref{sec:inference} predicts which dust parameters photometry and spectroscopy constrain in SED inference and presents an example fit of the nearby galaxy NGC 628.
We discuss the use of the formulation in SED inference and in forward models of galaxy populations in Section~\ref{sec:discussion} and conclude in Section~\ref{sec:conclusions}.
Throughout, the V band is at 5500\,\AA, optical depths are natural ($e$-folding), and attenuations $A_\lambda$ are in magnitudes.
\phantomsection\label{sec:metext}%
Unless stated otherwise, we use the Flexible Stellar Population Synthesis (FSPS) simple stellar populations (SSPs) \citep{Conroy_2009a,Conroy_2010a} with the MIST isochrones \citep{Choi_2016,Dotter_2016} and the C3K library \citep{Conroy_2018}, sampling the \citet{Chabrier_2003} initial mass function, at solar metallicity.

%% file: 2-formulation.tex
\section{Mathematical Formulation}\label{sec:formalism}
In this formulation, we write the fraction of the starlight of each age that escapes a galaxy as the Laplace transform of the distribution of dust columns toward the stars of that age, evaluated at the extinction curve.
We derive this relation from the radiative transfer equation, and then present the column distributions of star--dust geometries, the treatment of scattering, and the resulting infrared luminosity.

\subsection{Attenuation, Radiative Transfer, and Column Distributions}\label{sec:rt}

For a given galaxy SED, attenuation is defined as a function of wavelength ($\lambda$) as
\begin{equation}
  A_\lambda=-2.5\log_{10}\frac{L_\lambda^{\rm obs}}{L_\lambda^{\rm int}},
  \label{eq:Adef}
\end{equation}
where $L_\lambda^{\rm obs}$ and $L_\lambda^{\rm int}$ are the observed and intrinsic luminosities of the whole galaxy (the main symbols are listed in Table~\ref{tab:symbols}).
Since we infer the observed luminosity from the flux in the direction of the observer, $A_\lambda$ of a galaxy depends on the viewing angle.
Attenuation curves are $A_\lambda$ normalized by the V-band attenuation, $A_\lambda/A_V$.

\begin{figure*}[th]
  \centering\includegraphics[width=\textwidth]{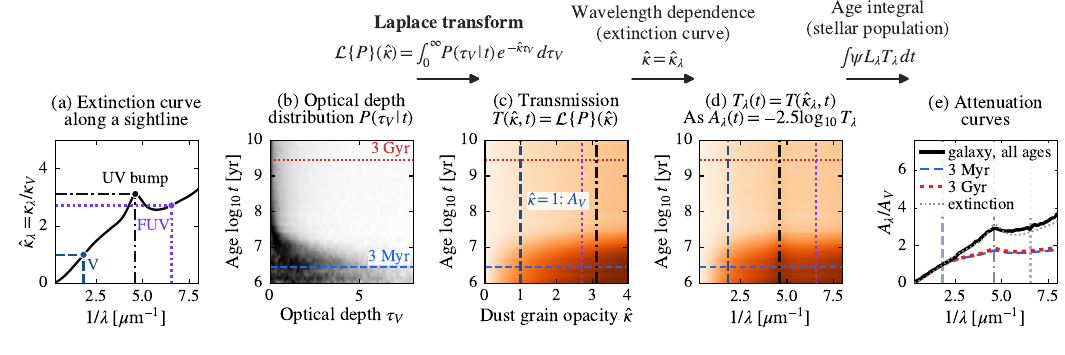}
  \caption{From the extinction curve and the geometry to the galaxy attenuation curve.
  (a) The extinction curve $\khl$; guide lines: V, the UV bump, and the far-UV.
  (b) $P(\tau_V\,|\,t)$ for stars of age $t$, each row scaled to its peak.
  (c) The Laplace transform of $P(\tau_V\,|\,t)$ along $\tau_V$, $T(\kh,t)$, as $A=-2.5\log_{10}T$ from 0 (white) to 3\,mag (dark).
  (d) Panel (c) evaluated at $\kh=\khl$ for each wavelength, $A_\lambda(t)$.
  (e) Normalized attenuation curves of single ages (3\,Myr dashed, 3\,Gyr dotted), the galaxy (black solid), and the extinction curve (gray dotted).
  The SFH is $\psi\propto e^{-t/6\,{\rm Gyr}}$ in lookback time, and (b) and (c) are exact histograms and sums over the particles.
  }\label{fig:laplace}
  \end{figure*}

The radiative transfer equation describes how the specific intensity at wavelength $\lambda$ ($I_\lambda$) changes along a ray.
The intensity increases due to the light emitted by stars along the ray and the light scattered in from other directions, and decreases due to dust absorption and scattering out of the ray.
We write the radiative transfer equation as
\begin{equation}
\begin{split}
  \frac{\dd I_\lambda}{\dd\ell}={}&-\rho_{\rm d}\kappa_\lambda I_\lambda+j_\lambda\\
  &+\rho_{\rm d}\kappa_\lambda\,\omega_\lambda\oint\Phi_\lambda(\hat n,\hat n')\,I_\lambda(\hat n')\,\frac{\dd\Omega'}{4\pi}.
\end{split}
  \label{eq:rte}
\end{equation}
Here $\ell$ is the path length along the ray.
The extinction term (absorption plus scattering out of the ray) is $-\rho_{\rm d}\kappa_\lambda I_\lambda$, where $\kappa_\lambda$ is the extinction opacity per unit mass and $\rho_{\rm d}$ is the dust mass density.
The term for scattering into the ray is $\rho_{\rm d}\kappa_\lambda\omega_\lambda\oint\Phi_\lambda(\hat n,\hat n')\,I_\lambda(\hat n')\,\frac{\dd\Omega'}{4\pi}$, where $\omega_\lambda$ is the albedo (the fraction of the extinction due to scattering) and the scattering phase function $\Phi_\lambda$ is the probability density, normalized to $\oint\Phi_\lambda\,\dd\Omega'/(4\pi)=1$, that a photon is scattered from direction $\hat n'$ into direction $\hat n$.
The light emitted by the stars is given by the stellar emission coefficient $j_\lambda$, the emission per unit volume per unit solid angle.

Let us first consider the case without light scattered into the sightline.
In that case, Equation~(\ref{eq:rte}) integrates along each ray to
\begin{equation}
  I_\lambda^{\rm obs}=\int j_\lambda(\ell)\,e^{-\tau_\lambda(\ell)}\,\dd\ell ,
  \label{eq:formal}
\end{equation}
because the light emitted at each point is then dimmed only by the dust in front of it, as measured by the optical depth $\tau_\lambda(\ell)$.
This optical depth between the point $\ell$ and the observer at $\ell_{\rm obs}$ is given by
\begin{equation}
  \tau_\lambda(\ell)=\int_{\ell}^{\ell_{\rm obs}}\rho_{\rm d}(\ell')\,\kappa_\lambda\,\dd\ell' .
  \label{eq:taulambda}
\end{equation}
If we treat the stars as point sources, the integral over the stellar emission becomes a sum with one term per star. We refer to the straight path from a star (or a star particle, which represents an SSP) to the observer as a sightline.

Each sightline has a single dust column, which we express as its V-band optical depth $\tau_V$.
With the normalized opacity $\khl\equiv\kappa_\lambda/\kappa_V$ (the extinction curve), the optical depth at wavelength $\lambda$ is $\tau_\lambda=\khl\tau_V$, and the column dims the starlight by $e^{-\tau_\lambda}$.
This scaling assumes that the dust grain mixture, and therefore $\khl$, is the same all along the sightline. We also assume the same dust grain mixture for all sightlines of the galaxy.
A galaxy contains many stars behind different columns, and its observed luminosity is the sum over its sightlines $j$, with stellar luminosities $L_{\lambda,j}$ and columns $\tau_{V,j}$,
\begin{equation}
  L^{\rm obs}_\lambda=\sum_jL_{\lambda,j}\,e^{-\khl\tau_{V,j}}.
  \label{eq:sum}
\end{equation}

The observed luminosity of an unresolved galaxy, whose many sightlines are observed as a single point source, is given by the same sum.
Dividing Equation~(\ref{eq:sum}) by the intrinsic luminosity, we get the mean of the single-sightline transmissions $e^{-\khl\tau_{V,j}}$, weighted by the stellar luminosity $L_{\lambda,j}$ of each sightline.
Since the position of a star affects this mean only through the column along its sightline, the observed light depends on the three-dimensional geometry only through the column distribution.
We note that a given star--dust geometry uniquely determines its column distribution, but the reverse is not true. Different star--dust geometries can have the same column distribution, and hence the same transmission.

Figure~\ref{fig:schematic} illustrates why the attenuation depends on stellar age. Young stars are located in the dusty arms where they formed, while old stars are distributed in a smoother, thicker disk.
Following the age-dependent column model of \citet{Charlot_2000}, we represent the complex star--dust geometry with a separate column distribution for each stellar age.
We write this distribution as $P(\tau_V\,|\,t)$, where $P(\tau_V\,|\,t)\,\dd\tau_V$ is the fraction of the stars of age $t$, by mass, that lie behind V-band optical depths between $\tau_V$ and $\tau_V+\dd\tau_V$.
Stars of one age and metallicity have the same spectrum per unit mass. The fraction by mass is therefore also the fraction of their light at all wavelengths.

The fraction of the light of stars of age $t$ that escapes at wavelength $\lambda$ is then the single-sightline transmission $e^{-\khl\tau_V}$ averaged over their columns,
\begin{equation}
  T_\lambda(t)=\int_0^\infty P(\tau_V\,|\,t)\,e^{-\khl\tau_V}\,\dd\tau_V\equiv\avg{e^{-\khl\tau_V}}_t ,
  \label{eq:T}
\end{equation}
where the angle brackets denote the average over the columns toward stars of age $t$.

Replacing $L_\lambda^{\rm obs}/L_\lambda^{\rm int}$ in Equation~(\ref{eq:Adef}) by $T_\lambda(t)$, we obtain the attenuation of the stars of age $t$,
\begin{equation}
  A_\lambda(t)=1.086\,\teff_\lambda(t),\qquad \teff_\lambda(t)\equiv-\ln T_\lambda(t),
  \label{eq:A}
\end{equation}
where $1.086=2.5\log_{10}e$.
This effective optical depth $\teff_\lambda$ is the optical depth of a uniform screen with the same transmission.
This means that, at each wavelength, the many sightlines of stars of one age act as a single sightline.

The same column distribution can be paired with any dust grain properties, since $P(\tau_V\,|\,t)$ depends only on the star--dust geometry and $\khl$ only on the dust grains.
Thus, for a given column distribution, $\teff$ depends on wavelength only through $\khl$, and is written $\teff(\kh)$, a function of the normalized opacity $\kh$.

By construction, $\khl=1$ at V. We thus have $A_V=1.086\,\teff(1)$, and the factor 1.086 cancels in the ratio $A_\lambda/A_V$.
The normalized attenuation curve of the stars of one age is then
\begin{equation}
  \frac{A_\lambda}{A_V}=\frac{\teff(\khl)}{\teff(1)}.
  \label{eq:AAV}
\end{equation}
For a single sightline, $\teff=\khl\tau_V$ and the attenuation curve is the extinction curve itself.
For a spread of columns, $A_V$ and $A_\lambda/A_V$ both follow from the same column distribution, whereas an empirical attenuation curve fixes $A_\lambda/A_V$ independently of $A_V$.

The intrinsic light of the stars with ages between $t$ and $t+\dd t$ is dimmed by the factor $T_\lambda(t)$ of Equation~(\ref{eq:T}). We integrate this dimmed light over all stellar ages to obtain the observed SED.
The observed SED of a galaxy with SFH $\psi(t)$, the stellar mass formed per unit time at lookback time $t$, and stellar metallicity $Z$ is given by
\begin{equation}
  L^{\rm obs}_\lambda=\int_0^{t_{\rm age}}\dd t\;\psi(t)\,L_\lambda(t,Z)\,T_\lambda(t),
  \label{eq:Lobs}
\end{equation}
where $L_\lambda(t,Z)$ is the luminosity of an SSP of age $t$ and metallicity $Z$ per unit stellar mass formed, and $t_{\rm age}$ is the age of the galaxy.
The transmission multiplies the light of each age separately, which means that the SED is linear in $\psi(t)$ for any $P(\tau_V\,|\,t)$.
The galaxy attenuation is given by Equation~(\ref{eq:Adef}) with this $L^{\rm obs}_\lambda$.
Thus, the transmission of the galaxy is the mean of $T_\lambda(t)$ weighted by the intrinsic light $\psi(t)\,L_\lambda(t,Z)$ of each age.

\needspace{4\baselineskip}
\subsection{Laplace Transform}\label{sec:laplace}

\input{tables/families.tex}

For a function $f(x)$ defined at $x\ge0$, the Laplace transform is defined as
\begin{equation}
  \Lap\{f\}(s)=\int_0^\infty f(x)\,e^{-sx}\,\dd x ,
  \label{eq:laplace}
\end{equation}
where $s\ge0$ is the transform variable.
The transmission of Equation~(\ref{eq:T}) is simply the Laplace transform of $P(\tau_V\,|\,t)$ evaluated at $\khl$,
\begin{equation}
  \Lap\{P(\cdot\,|\,t)\}(\khl)=T_\lambda(t),
  \label{eq:Tlaplace}
\end{equation}
so that $f$ is $P(\cdot\,|\,t)$, $x$ is $\tau_V$, and $s$ is $\khl$.
A key point is that the Laplace transforms of many column distributions are known in closed form.

Figure~\ref{fig:laplace} shows each step of the transform for the galaxy of Figure~\ref{fig:schematic}.
For this illustration, we use the Milky Way grains of \citet{Weingartner_2001} and the column distributions of that galaxy, and evaluate the transform at the extinction curve itself (panel a).
The dust columns toward young stars are larger than those toward old stars (panel b).
Evaluating the transform of these column distributions (panel c) at the opacity of each wavelength (panel d), we obtain the attenuation curve of each age.
The transmission of the whole galaxy is then the light-weighted mean of the transmissions of each age, which gives the galaxy attenuation curve (panel e).

\needspace{4\baselineskip}
\subsection{Column Distributions of Star--Dust Geometries}\label{sec:geom}

Many published star--dust geometries can be written as column distributions.
They range from a uniform screen and a covering fraction, through stars mixed with the dust (a slab, a sphere, and a beta distribution), to clumpy media (Poisson clumps, gamma or lognormal column distributions, mega-grains, and a spectrum of clump depths; \citealt{Natta_1984,Varosi_1999,Fischera_2003,Fischera_2005}).
Table~\ref{tab:families} and Appendix~\ref{app:families} show the column distribution of each case and its transmission $T(\kh,t)$ at a given age.
In the table, $\tau_0$ is a V-band column, $\avg{\tau_V}$ is the mean column, $\fu$ is the unobscured fraction, and $\theta$ is the clump depth, the scale parameter of the gamma distribution $P_\gamma$, for which it equals ${\rm Var}(\tau_V)/\avg{\tau_V}$.
The spectrum of clump depths has an index $\alpha$, and $\alpha=0$ is the gamma distribution (Appendix~\ref{app:families} defines the other symbols with their derivations).

A convenient property of the Laplace transform is that the transmissions of these column distributions combine by a product or by a weighted sum. For layers of dust with statistically independent columns, such as a birth cloud and the diffuse interstellar medium, the transmissions multiply \citep{Charlot_2000}.
If instead a fraction $w$ of the light passes through one column distribution and the rest through another, the transmission is the weighted sum of their transmissions.
Here $w$ is the same at every wavelength, because the two parts have the same intrinsic spectrum at a given stellar age.
For two distributions with transmissions $T_{\lambda,1}$ and $T_{\lambda,2}$, the transmissions of the layers and of the mixture are
\begin{equation}
\begin{split}
  T_\lambda&=T_{\lambda,1}\,T_{\lambda,2}\quad\text{(layers)},\\
  T_\lambda&=w\,T_{\lambda,1}+(1-w)\,T_{\lambda,2}\quad\text{(mixture)},
\end{split}
  \label{eq:combine}
\end{equation}
and Appendix~\ref{app:fam:layers} derives the product.

For a general column distribution $P(\tau_V\,|\,t)$, we derive the transmission from a histogram.
Using a histogram of particle columns, we can predict the attenuation curve of a simulated galaxy without running radiative transfer simulations.
For each column, we need only the sum of the dust mass along the line of sight to the star, which does not depend on wavelength.
Let us consider a histogram in which each bin spans columns from $\tau_{k-1}$ to $\tau_{k-1}+\Delta_k$ and contains a fraction $p_k$ of the light, spread uniformly over the bin.
The density of the bin is then $p_k/\Delta_k$ over that interval.
With $u=\tau_V-\tau_{k-1}$ the column above the lower edge of the bin ($0\le u\le\Delta_k$), the transmission of the bin is
\begin{equation}
\begin{split}
  \frac{p_k}{\Delta_k}\int_{\tau_{k-1}}^{\tau_{k-1}+\Delta_k}e^{-\kh\tau_V}\,\dd\tau_V
  &=p_k\,e^{-\kh\tau_{k-1}}\,\frac{1}{\Delta_k}\int_0^{\Delta_k}e^{-\kh u}\,\dd u\\
  &=p_k\,e^{-\kh\tau_{k-1}}\,\frac{1-e^{-\kh\Delta_k}}{\kh\Delta_k}.
\end{split}
  \label{eq:hist-bin}
\end{equation}
The factor $e^{-\kh\tau_{k-1}}$ is the screen transmission of column $\tau_{k-1}$, and $(1-e^{-\kh\Delta_k})/(\kh\Delta_k)$ is the slab transmission of stars mixed through a slab of column $\Delta_k$ (Equation~(\ref{eq:fam-slab}) with $\tau_0=\Delta_k$).
Thus, each bin acts as a mixed slab of column $\Delta_k$ behind a uniform screen of column $\tau_{k-1}$.
The light fractions of the bins sum to $1-\fu$, where $\fu$ is the unobscured light fraction at $\tau_V=0$. We add the bins, starting from $\tau_V=0$, and this unobscured light to obtain the transmission of a histogram of particle columns,
\begin{equation}
  T(\kh)=\fu+\sum_k p_k\,e^{-\kh\tau_{k-1}}\frac{1-e^{-\kh\Delta_k}}{\kh\Delta_k}.
  \label{eq:hist}
\end{equation}
If a fraction $\fu$ of the light is unobscured, the attenuation has the upper limit $A_\lambda\le-2.5\log_{10}\fu$, however large the dust columns toward the other stars are.

\subsection{Scattering}\label{sec:eff}

The transmission above does not include the light scattered into the line of sight.
The effective opacity for the attenuation of a galaxy therefore depends on how much of the scattered light reaches the observer.

For the light that is not scattered, line-of-sight ray-tracing models \citep[e.g.,][]{Vijayan_2021}, Monte Carlo radiative transfer \citep[e.g.,][]{Camps_2015,Narayanan_2021}, and this formulation all evaluate the same integral in Equation~(\ref{eq:formal}).
However, they differ in the treatment of the star--dust geometry and the scattered light.
The formulation presented here evaluates the unscattered part after averaging over sightlines, as in Equation~(\ref{eq:T}), and includes scattered light only through the effective opacity.

The effective opacity $\kappa_\lambda(1-\omega_\lambda)^\eta$ is known in three limits: the loss of all scattered light, the loss of absorbed light only, and diffusion through many scatterings,
\begin{equation}
  \kappa_\lambda,\qquad(1-\omega_\lambda)\,\kappa_\lambda,\qquad\kappa_\lambda\sqrt{1-\omega_\lambda}.
  \label{eq:limits}
\end{equation}
The first is the extinction opacity, which applies when all scattered light is lost, as toward a single star. The second is the absorption opacity, which applies when light is lost only through absorption, as for scattering only in the forward direction.
The third has a square-root dependence on $1-\omega_\lambda$ in the diffusion limit for isotropic scattering \citep{Rybicki_1979}, with a geometry-dependent prefactor of order unity left unspecified.

Since the three limits are the powers 0, 1, and 1/2 of $1-\omega_\lambda$, we interpolate between them with the effective opacity $\kappa_\lambda(1-\omega_\lambda)^\eta$.
\citet{Varosi_1999} used a power of $1-\omega_\lambda$ to interpolate the escape of light from a source at the center of a homogeneous sphere.
The exponent runs from 1 when the sphere is optically thin to $1/2$ when it is optically thick and the scattering is isotropic.
In this notation, the two limits of \citet{Charlot_2000} for the effect of scattering are $\eta=1$ for forward scattering and $\eta=1/2$ for isotropic scattering (their Section~2 and Equation~19).
In the formulation presented here, the albedo $\omega_\lambda$ describes the wavelength dependence of the scattering, and we assume the same scattering index $\eta$ at all wavelengths.

From here on, $\tau_V$ denotes the V-band optical depth at the effective opacity.
It is related to the V-band extinction optical depth of Equation~(\ref{eq:taulambda}) by $\tau_V=(1-\omega_V)^\eta\,\tau_{V,{\rm ext}}$.
We then evaluate the Laplace transform at the effective extinction curve
\begin{equation}
  \kh^{\rm eff}_\lambda=\frac{\kappa_\lambda\,(1-\omega_\lambda)^\eta}{\kappa_V\,(1-\omega_V)^\eta},
  \label{eq:eta}
\end{equation}
instead of at $\khl$.

We leave the index free because the fraction of the scattered light that returns into the line of sight depends on the star--dust geometry and the viewing angle as well as the dust grain properties.
One index at all wavelengths is an approximation, because the asymmetry parameter of the dust grains $g_\lambda$, the mean cosine of the scattering angle, also varies with wavelength.
In Monte Carlo calculations of dusty slabs, one index reproduces the attenuation curves averaged over viewing angles to an rms of about 0.03 in $A_\lambda/A_V$ (Figure~\ref{fig:scatter} in Appendix~\ref{app:mc}).
The index is not restricted to the range of these limits, and it can exceed 1 for face-on views due to more light scattered into the sightline \citep{Baes_2001}.

For a given distribution of $\tau_V$, the index changes only the extinction curve at which the transform is evaluated, so all closed-form results of Table~\ref{tab:families} hold for any fixed $\eta$.
These include the bound that the attenuation curve of stars of one age is never steeper than $\kh^{\rm eff}_\lambda$ (Appendix~\ref{res:bounds}).
Changes in the dust grain properties with metallicity, as suggested by the attenuation curves of \citet{Shivaei_2020}, and with dust grain evolution \citep{Asano_2014,Hirashita_2020} are included in the formulation only through the extinction curve $\khl$ and the albedo $\omega_\lambda$, which together determine the effective extinction curve.

\subsection{Infrared Luminosity and the IRX--\texorpdfstring{$\beta_{\rm UV}$}{beta\_UV} Relation}\label{sec:irxbmath}

The starlight absorbed by dust is re-emitted in the infrared, as in energy-balance SED codes \citep{Dacunha_2008,Boquien_2019}.
We compute the absorbed luminosity $L_{\rm abs}$ from the transmission $T^{\rm abs}_\lambda(t)$ at the normalized absorption opacity
\begin{equation}
  \kh^{\rm abs}_\lambda=\frac{\kappa_\lambda\,(1-\omega_\lambda)}{\kappa_V\,(1-\omega_V)^\eta}.
  \label{eq:kabs}
\end{equation}
The numerator is the true absorption opacity, because only absorbed light heats the dust, whereas Equation~(\ref{eq:eta}) uses $(1-\omega_\lambda)^\eta$ for the light that leaves the galaxy.
The denominator matches Equation~(\ref{eq:eta}) because $\tau_V$ is defined at the effective opacity.
The luminosity that the dust absorbs from the stars of all ages is then
\begin{equation}
  L_{\rm abs}=\int\dd t\;\psi(t)\int_{912\,\text{\AA}}^{\infty}\dd\lambda\;L_\lambda(t,Z)\,\big[1-T^{\rm abs}_\lambda(t)\big],
  \label{eq:labs}
\end{equation}
where the lower limit excludes the ionizing photons, which are absorbed mainly by the hydrogen gas in H\,\textsc{ii} regions.

Inside H\,\textsc{ii} regions, dust also absorbs a fraction $f_{\rm lost}$ of all ionizing photons.
We include this energy in the infrared luminosity, $L_{\rm IR}=L_{\rm abs}+f_{\rm lost}L_{\rm ion}$, where $L_{\rm ion}$ is the intrinsic luminosity at wavelengths below 912\,\AA.

As $L_{\rm abs}$ is an integral over stellar age, we can also obtain the fraction of the absorbed luminosity from stars of each age.
The dust heating by old stars thus follows from the SFH and the star--dust geometry.
For a galaxy observed from one viewing angle, this energy balance is exact if no light is scattered and the transmission is the same in every direction. We test the energy balance for slabs with scattering using Monte Carlo calculations in Appendix~\ref{app:mc}.

The infrared excess, ${\rm IRX}\equiv L_{\rm IR}/(\lambda L_\lambda^{\rm obs})_{1600}$, and the UV slope $\beta_{\rm UV}$, the local slope of $L_\lambda^{\rm obs}\propto\lambda^{\beta_{\rm UV}}$ at 1600\,\AA\ (measured in practice from a pair of bands or over a wavelength window), form a standard observational diagnostic of dust attenuation \citep{Meurer_1999}.
As the amount of dust increases, the transmission at 1600\,\AA\ decreases and IRX thus increases, while $\beta_{\rm UV}$ becomes redder because the attenuation curve rises toward shorter wavelengths.
With the transmission $T_{1600}=(\lambda L_\lambda^{\rm obs})_{1600}/(\lambda L_\lambda^{\rm int})_{1600}$, the infrared excess is
\begin{equation}
  {\rm IRX}=\frac{L_{\rm IR}}{(\lambda L_\lambda^{\rm int})_{1600}\,T_{1600}}.
  \label{eq:irxb-full}
\end{equation}
We define the energy factor $B$ as the infrared luminosity relative to the luminosity removed per unit $\ln\lambda$ at 1600\,\AA,
\begin{equation}
  B\equiv\frac{L_{\rm IR}}{(\lambda L_\lambda^{\rm int})_{1600}\,(1-T_{1600})},
  \label{eq:irxb-B}
\end{equation}
so the infrared excess takes the compact form
\begin{equation}
  {\rm IRX}=B\left(\frac{1}{T_{1600}}-1\right).
  \label{eq:irxb-irx}
\end{equation}
The numerator of $B$ is an integral of the intrinsic spectrum weighted by $1-T^{\rm abs}_\lambda$, plus the ionizing term.
Thus, the factor $B$ varies with the SFH and the dust grain properties as well as with the dust column and the star--dust geometry. As a result, the same UV transmission can correspond to different values of IRX.

%% file: tables/families.tex
\begin{table*}
\newcommand{\famcol}[1]{\parbox[t]{0.30\textwidth}{\raggedright #1}}
\newcommand{\famnote}[1]{\parbox[t]{0.12\textwidth}{\raggedright #1}}
\caption{Column distributions at fixed stellar age and their Laplace transforms
$T(\kh,t)=\displaystyle\int_0^\infty P(\tau_V\,|\,t)\,e^{-\kh\tau_V}\,\dd\tau_V$.\label{tab:families}}
\renewcommand{\arraystretch}{1.45}
\begin{tabular*}{\textwidth}{@{\extracolsep{\fill}}llll@{}}
\hline\hline
Geometry & $P(\tau_V\,|\,t)$ & $T(\kh,t)$ & Derivation \\
\hline
Uniform screen & \famcol{$\delta(\tau_V-\tau_0)$} & \famcol{$e^{-\tau_0\kh}$} & \famnote{Appendix~\ref{app:fam:screen}} \\\noalign{\vskip 6pt}
Covering fraction & \famcol{$\fu\,\delta(\tau_V)+(1-\fu)\,\delta(\tau_V-\tau_0)$} & \famcol{$\fu+(1-\fu)\,e^{-\tau_0\kh}$} & \famnote{Appendix~\ref{app:fam:mix}} \\\noalign{\vskip 6pt}
Stars mixed in a slab & \famcol{$1/\tau_0$ on $[0,\tau_0]$} & \famcol{$(1-e^{-\tau_0\kh})/(\tau_0\kh)$} & \famnote{Appendix~\ref{app:fam:slab}} \\\noalign{\vskip 6pt}
Stars mixed in a sphere & \famcol{$\dfrac{3}{4\tau_0}\!\left[1-\left(\dfrac{\tau_V}{2\tau_0}\right)^2\right]$ on $[0,2\tau_0]$} & \famcol{$3[2q^2-1+(2q+1)e^{-2q}]/(8q^3)$, $q=\tau_0\kh$} & \famnote{Appendix~\ref{app:fam:sphere}} \\\noalign{\vskip 6pt}
Beta (finite interval) & \famcol{$\dfrac{(\tau_V/\tau_{\rm max})^{a-1}(1-\tau_V/\tau_{\rm max})^{b-1}}{{\rm B}(a,b)\,\tau_{\rm max}}$ on $(0,\tau_{\rm max})$} & \famcol{$M(a;a+b;-\tau_{\rm max}\kh)$, Kummer's $M$} & \famnote{Appendix~\ref{app:fam:beta}} \\\noalign{\vskip 6pt}
Poisson clumps & \famcol{$\displaystyle\sum_{n=0}^{\infty}e^{-N}\dfrac{N^n}{n!}\,\delta(\tau_V-n\tau_c)$} & \famcol{$\exp[-N(1-e^{-\tau_c\kh})]$} & \famnote{Appendix~\ref{app:fam:poisson}} \\\noalign{\vskip 6pt}
Gamma (clumpy) & \famcol{$\dfrac{\tau_V^{\avg{\tau_V}/\theta-1}\,e^{-\tau_V/\theta}}{\Gamma(\avg{\tau_V}/\theta)\,\theta^{\avg{\tau_V}/\theta}}$} & \famcol{$(1+\theta\kh)^{-\avg{\tau_V}/\theta}$} & \famnote{Appendix~\ref{app:fam:gamma}} \\\noalign{\vskip 6pt}
Gamma plus unobscured & \famcol{$\fu\,\delta(\tau_V)+(1-\fu)\,P_\gamma(\tau_V)$} & \famcol{$\fu+(1-\fu)(1+\theta\kh)^{-\avg{\tau_V}/\theta}$} & \famnote{Appendix~\ref{app:fam:mix}} \\\noalign{\vskip 6pt}
Mega-grain & \famcol{screen of dust between the clumps, with a Poisson number of spherical clumps} & \famcol{$e^{-\tau_{\rm icm}\kh}\exp[-N\,P_{\rm int}(\tau_c\kh)]$} & \famnote{Appendix~\ref{app:fam:mega}} \\\noalign{\vskip 6pt}
Lognormal & \famcol{$\dfrac{1}{\tau_V\sigma\sqrt{2\pi}}\exp\!\left[-\dfrac{(\ln\tau_V-\mu)^2}{2\sigma^2}\right]$} & \famcol{numerical} & \famnote{Appendix~\ref{app:fam:lognormal}} \\\noalign{\vskip 6pt}
Independent layers & \famcol{$\displaystyle\int_0^{\tau_V}P_1(\tau)\,P_2(\tau_V-\tau)\,\dd\tau$} & \famcol{$T_1(\kh)\,T_2(\kh)$} & \famnote{Appendix~\ref{app:fam:layers}} \\\noalign{\vskip 6pt}
\parbox[t]{1.25in}{\raggedright Clumps with a spectrum of depths} & \famcol{Poisson numbers of clumps with the spectrum $n(\tau_c)\propto\tau_c^{-1-\alpha}e^{-\tau_c/\theta}$} & \famcol{$\exp\{-(\avg{\tau_V}/\theta)[(1+\theta\kh)^\alpha-1]/\alpha\}$} & \famnote{Appendix~\ref{app:general}} \\
\hline
\end{tabular*}
\end{table*}

%% file: 3-rt-tests.tex
\begin{figure}[t]
\centering\includegraphics[width=\columnwidth]{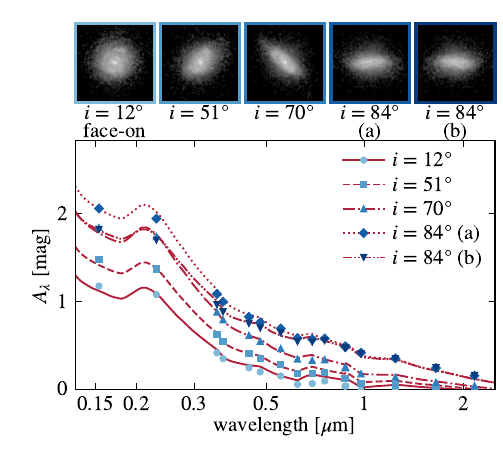}
\caption{Five dust-attenuated V-band images of one TNG50-\textsc{SKIRT} galaxy (subhalo 599865); images (a) and (b) are both at $84^\circ$, from opposite directions.
In the bottom panel, points show the radiative-transfer attenuation and lines show the attenuation calculated with the Laplace formulation from the particle dust columns with the inclination-dependent index, one line style per image.
}\label{fig:atlas_views}
\end{figure}

\section{Tests Against Radiative Transfer}\label{sec:atlas}

Here we test the Laplace transform and the effective-opacity treatment of scattering against radiative transfer on the same star--dust geometry.
We use the dust columns toward the star particles of a simulation, without assuming a parametric column distribution.
For each image (a single view of a simulated galaxy from a given viewing angle), we calculate the attenuation from the histogram of the dust columns toward the star particles (Equation~(\ref{eq:hist})). Once the columns are given, this calculation takes about 25\,ms per image on one CPU core, of which the Laplace transform itself takes only 0.3\,ms.

\subsection{Images and Method}\label{sec:atlasmethod}

The TNG50-\textsc{SKIRT} Atlas of \citet{Baes_2024} contains radiative-transfer images of galaxies at $z=0$ from the cosmological magnetohydrodynamical simulation IllustrisTNG50 \citep{Nelson_2019,Pillepich_2019}, calculated both with and without dust from five viewing angles.
The radiative transfer simulations use the diffuse-ISM THEMIS dust grains \citep{Jones_2017} at every location and, for stars younger than 10\,Myr, the MAPPINGS~III templates \citep{Groves_2008}, which include the photodissociation regions around these stars.
We measure the attenuation in 16 bands from the far-UV to $K_s$ using the ratio of the dust-attenuated to the dust-free image flux.
For the comparison, we use the 186 dust-attenuated images with $A_V\ge0.1$, which cover 43 galaxies (Appendix~\ref{app:atlas}).

For the calculation with the formulation, we use the same THEMIS dust grains and MAPPINGS~III templates as in the radiative transfer.
Since TNG50 does not resolve birth clouds, we also use the templates to account for absorption in the birth clouds.
We fix the V-band extinction optical depth $\tau_{V,{\rm ext}}$ of each sightline to its value in the simulation, and the optical depth at wavelength $\lambda$ is then $\tau_\lambda=\tau_{V,{\rm ext}}\,\kappa_\lambda(1-\omega_\lambda)^\eta/\kappa_V$ (Section~\ref{sec:eff}).
With $\tau_{V,{\rm ext}}$ fixed, the scattering index changes both the amplitude and the shape of the attenuation.
The residual is the difference between the attenuation calculated with the Laplace formulation and the attenuation from the radiative transfer simulations.

\subsection{Accuracy of the Effective Opacity}\label{sec:atlasresults}

With the scattering index fixed at the absorption limit, $\eta=1$, the Laplace formulation has no free parameters. We find that the formulation then reproduces the attenuation of the radiative transfer simulations to an rms of 0.11\,mag over the sample (Table~\ref{tab:atlas_rms}).
The residual is largest in the UV, where the rms is 0.20\,mag against 0.09\,mag in the optical and near-infrared.
The fraction of scattered light that returns into the line of sight changes with the viewing angle.
We therefore run a second comparison in which the scattering index $\eta$ varies linearly with $\cos i$, where $i$ is the inclination angle.
We find a fitted scattering index of $\eta(i)=0.49+0.35\cos i$, which rises from 0.49 edge-on to 0.84 face-on. This inclination-dependent index lowers the sample rms to 0.066\,mag.
The rms is 0.067\,mag when each galaxy in turn is excluded from the fit and predicted from the other galaxies.

With the inclination-dependent index, the agreement is best in the optical and near-infrared, with an rms of 0.046\,mag compared with 0.143\,mag in the UV (Table~\ref{tab:atlas_rms}).
In the far-UV, the median residual is $-0.078$\,mag (Figure~\ref{fig:atlas_resid} in Appendix~\ref{app:atlas}), compared with $-0.176$\,mag at $\eta=1$.
The formulation also predicts a smaller change in the UV slope due to dust attenuation than the radiative transfer, with a median of 0.10 instead of 0.23 between the \textit{GALEX} bands.

{\setlength{\tabcolsep}{11.5pt}
\begin{deluxetable}{lccc}
\tablewidth{\columnwidth}
\tabletypesize{\footnotesize}
\tablecaption{Root Mean Square Error (mag) of the Laplace Formulation Against Radiative Transfer Simulations\label{tab:atlas_rms}}
\tablehead{\colhead{} & \colhead{$\eta=1$} & \colhead{fitted} & \colhead{best $\eta$} \\[-6pt]
\colhead{Bands} & \colhead{(absorption)} & \colhead{$\eta(i)$} & \colhead{per image}}
\startdata
All 16 & 0.110 & 0.066 & 0.051 \\
UV & 0.200 & 0.143 & 0.111 \\
Optical--NIR & 0.090 & 0.046 & 0.035 \\
\enddata
\end{deluxetable}
}
Figure~\ref{fig:atlas_views} shows the comparison between the radiative transfer and the Laplace formulation with the inclination-dependent index for one galaxy at inclinations from $12^\circ$ to $84^\circ$.
The attenuation curve flattens from face-on to edge-on, with the V-band attenuation rising by a factor of 4.6 and the far-UV attenuation by less than a factor of two.
We find that the attenuation predicted by the Laplace formulation follows this flattening, with an rms over the bands of 0.03--0.05\,mag in each image.

%% file: 4-fiducial.tex
\section{The Fiducial Model}\label{sec:fiducial}

\begin{figure}[!t]
\centering\includegraphics[width=\columnwidth]{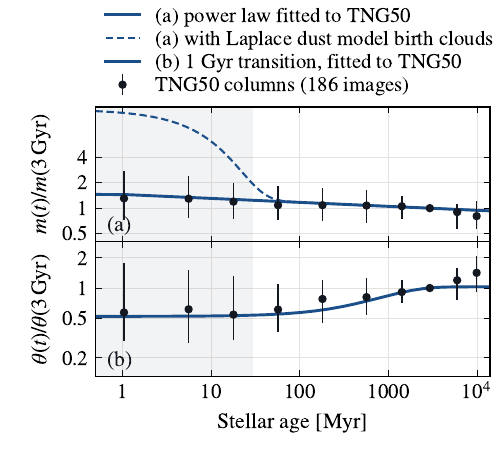}
\caption{Mean dust column (a) and clump depth (b) in TNG50-\textsc{SKIRT} against stellar age, relative to the 2--4\,Gyr bin of each image.
Circles: medians and 16--84\% ranges over the images.
Solid lines: fits to TNG50 of a power law in stellar age (a) and of a single transition over 1\,Gyr (b).
Shaded: stellar ages not resolved in TNG50.
The dashed line in (a) is the mean dust column of the youngest stars once birth clouds are included.}\label{fig:age_columns}
\end{figure}

\begin{figure*}[!t]
\centering\includegraphics[width=\textwidth]{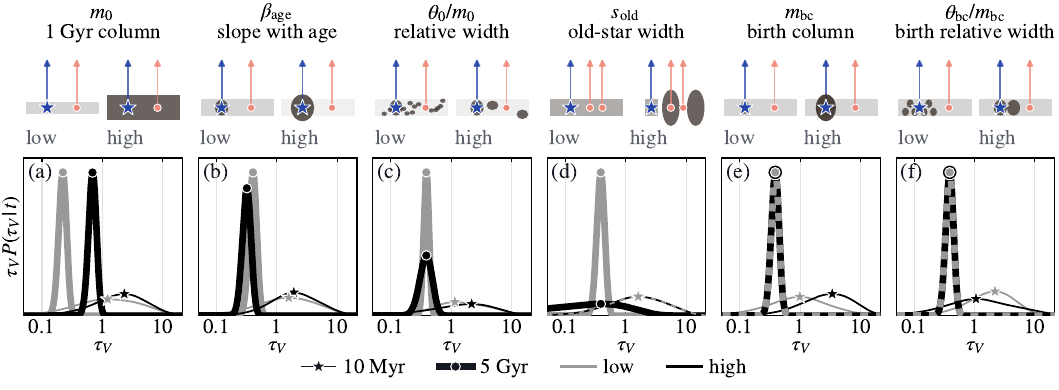}
\caption{Meaning of the geometry parameters: the sketches show a low and a high value of each parameter, above the dust column distributions they produce.
The parameters are (a) $m_0$, (b) $\beta_{\rm age}$, (c) $\theta_0/m_0$, (d) $s_{\rm old}$, (e) $m_{\rm bc}$, and (f) $\theta_{\rm bc}/m_{\rm bc}$; arrows show sightlines toward the observer.
The lower panels show $\tau_V P(\tau_V\,|\,t)$ at 10\,Myr (thin lines with stars) and 5\,Gyr (thick lines with circles) for the low (gray) and high (black) values.
Dashed gray and black lines show curves that coincide.
}\label{fig:param_intuition}
\end{figure*}

The Laplace dust model is the fiducial model built on the Laplace transform formulation of Section~\ref{sec:formalism}.
It has two parts.
The first is a physical dust grain model for the wavelength dependence, in which the abundance of the dust grains that produce the UV bump ($\fC$) and the scattering index ($\eta$) are free parameters.
The second is an age-dependent star--dust geometry of two layers, the diffuse dust and the birth clouds, whose dust column distributions are motivated by radiative transfer simulations.
In this section, we define the parametrization of the model, show how each parameter changes the attenuation curve, and discuss the computational cost of the model.

\input{tables/params.tex}

\subsection{Wavelength Dependence: Dust Grains and Scattering}\label{sec:grains}

We adopt the Milky Way dust grain model of WD01 with $R_V=3.1$, a mixture of carbonaceous and silicate dust grains.
The only dust grain inputs of the formulation are the tables $\khl$ and $\omega_\lambda$ of this mixture. These tables are used at all stellar ages.
The PAH and very small carbonaceous dust grains of the mixture produce the 2175\,\AA\ bump (Figure~\ref{fig:grains}a in Appendix~\ref{app:wd01}).
We define the abundance $\fC$ of these dust grains relative to the MW, such that $\fC=1$ is the WD01 MW abundance and $\fC=0$ removes them.
We leave $\fC$ free, since the observed strength of the bump varies among galaxies \citep{Kriek_2013,Salim_2018} and both the dust grains and the star--dust geometry can contribute to this variation.
In some models with MW dust grains, the star--dust geometry alone can nearly remove the bump \citep{Granato_2000,Panuzzo_2007a,Narayanan_2018a}, whereas other models reproduce attenuation curves without a bump only when the bump carriers are absent or reduced \citep{Gordon_1997,Witt_2000,Fischera_2011,Seon_2016}.

\subsection{Age-Dependent Star--Dust Geometry}\label{sec:params}\label{sec:clumpy}\label{sec:columns}

We describe the star--dust geometry by one dust column distribution for each stellar age. The gamma distribution is a flexible two-parameter continuous family on $(0,\infty)$. We adopt it because its Laplace transform, and thus the transmission, has a closed form,
\begin{equation}
  T(\kh)=(1+\theta\kh)^{-m/\theta},
  \label{eq:gammaclumps}
\end{equation}
where $m=\avg{\tau_V}$ is the mean dust column, $\theta$ is the clump depth of Section~\ref{sec:geom}, and $\theta/m$ is the relative variance of the dust columns.
Intuitively, this distribution describes the dust column of a sightline through many independently placed, shallow clumps.
As $\theta\to0$ at a fixed mean dust column, Equation~(\ref{eq:gammaclumps}) becomes the transmission of a uniform screen, $e^{-m\kh}$.
When $\theta$ is comparable to $m$, the gamma distribution is simply a flexible description of the dust columns.

We base the functional forms of the age dependence of the dust columns on the TNG50-\textsc{SKIRT} images. For these images, we find that a gamma distribution fitted to the particle dust columns of each stellar age recovers the mean dust column to within 5\%.
In these fits, the clump depth of young stars is about half that of old stars (Figure~\ref{fig:age_columns}).

\begin{figure*}[!t]
\centering\includegraphics[width=\textwidth]{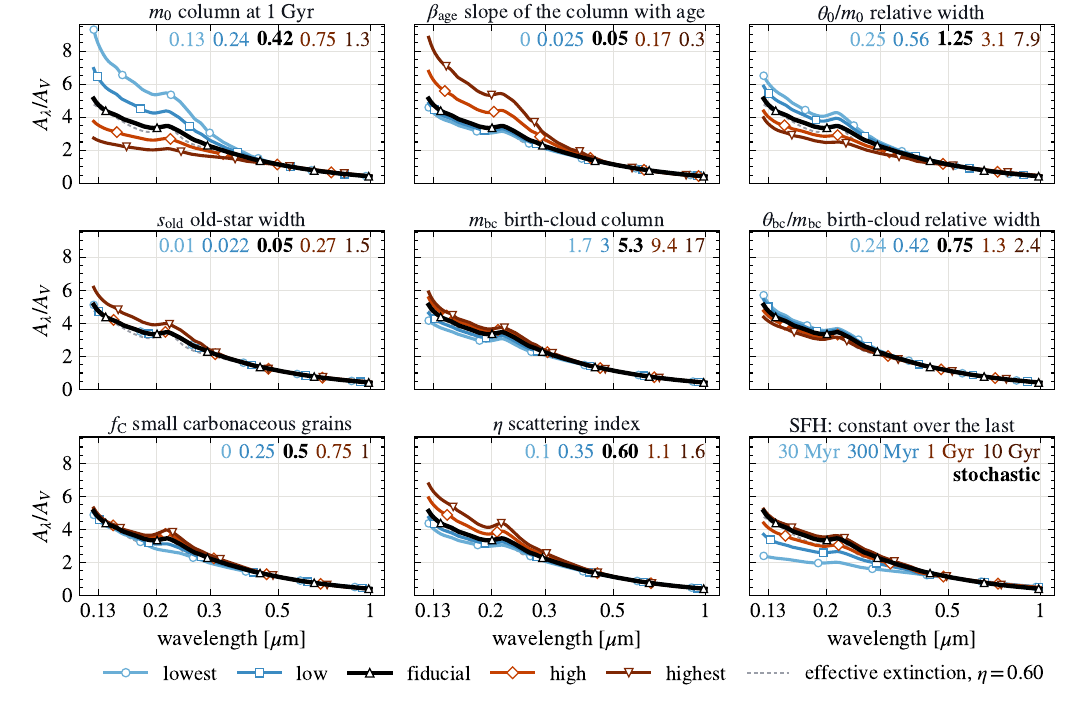}
\caption{Effect of each parameter of the Laplace dust model and of the SFH, varied one at a time about the default values of Table~\ref{tab:params} (thick black line), on the galaxy attenuation curve.
The panels are grouped by physical role: the diffuse dust ($m_0$, $\beta_{\rm age}$, $\theta_0/m_0$; top row), the old stars and the birth clouds ($s_{\rm old}$, $m_{\rm bc}$, $\theta_{\rm bc}/m_{\rm bc}$; middle row), and the dust grains and the SFH ($\fC$, $\eta$, SFH; bottom row).
In the $s_{\rm old}$ panel, the highest value, 1.48, is the median old-star width of the TNG50 images.
The SFH panel shows constant SFHs that began 30\,Myr to 10\,Gyr ago.
The fiducial SFH (stochastic) is a delayed-$\tau$ SFH (age 10\,Gyr, $\tau_{\rm SF}=3$\,Gyr) with random fluctuations of 0.35\,dex over the last 4\,Gyr.
The thin dashed line is the effective extinction curve at $\eta=0.6$.}\label{fig:params}
\end{figure*}

We describe the mean column of the diffuse dust in front of stars of age $t$ by a power law,
\begin{equation}
  m(t)=m_0\left(\frac{t}{1\,{\rm Gyr}}\right)^{-\beta_{\rm age}},
  \label{eq:mt}
\end{equation}
where $m_0$ is the dust column at a stellar age of 1\,Gyr, which determines the attenuation amplitude, and $\beta_{\rm age}$ is the age slope.
For stars younger than 1\,Myr, we fix the dust column to its value at that stellar age.
We note that $m_0$, the mean dust column toward stars of 1\,Gyr, corresponds to a dust surface density along these sightlines,
\begin{equation}
  \Sigma_{\rm dust}=\frac{m_0}{(1-\omega_V)^\eta\,\kappa_V},
  \label{eq:sigmadust}
\end{equation}
where $\kappa_V$ is the dust opacity at V.

The clump depth also depends on stellar age. It changes from $\theta_0$ for the youngest stars to $\theta_{\rm old}$ for the old stars over a timescale of 1\,Gyr,
\begin{equation}
  \theta(t)=\theta_0\left[1+(R_\theta-1)\left(1-e^{-t/1\,{\rm Gyr}}\right)\right],
  \label{eq:thetat}
\end{equation}
where $R_\theta=\theta_{\rm old}/\theta_0$.
The free parameter for the clump depth of the youngest stars is the relative width, $\theta_0/m_0$.
We define the old-star width $s_{\rm old}$ as the square root of the relative clump depth of the old stars, $s_{\rm old}^2=\theta_{\rm old}/m_0$. The ratio of the two clump depths is then
\begin{equation}
  R_\theta=\frac{s_{\rm old}^2}{\theta_0/m_0}
  \label{eq:Rtheta}
\end{equation}
and is not an additional free parameter.
For $s_{\rm old}$ below about 0.13, we find that the diffuse dust in front of the old stars is nearly a uniform screen and the attenuation curve is nearly the same for all widths.
We fix $s_{\rm old}$ to the default value of Table~\ref{tab:params}, which is within this uniform-screen limit (Section~\ref{sec:defaults}).

As in the two-component picture of \citet{Charlot_2000}, light from a young star first crosses its own birth cloud, which we treat as a second layer with gamma columns, independent of the age-dependent diffuse dust optical depth distributions.
We assume that its mean dust column falls with stellar age as the birth clouds disperse,
\begin{equation}
  m_{\rm bc}(t)=m_{\rm bc}\,e^{-t/t_{\rm bc}},
  \label{eq:mbct}
\end{equation}
where $m_{\rm bc}$ is the birth-cloud column of the youngest stars and $t_{\rm bc}=10$\,Myr is assumed as its e-folding time.
The clump depth of the birth clouds, $\theta_{\rm bc}$, is assumed to be independent of stellar age and is reported as the relative width $\theta_{\rm bc}/m_{\rm bc}$.
Figure~\ref{fig:param_intuition} shows the geometric meaning of each of these parameters.

For stars of age $t$, the transmission is the product of Equation~(\ref{eq:gammaclumps}) for the two independent layers (Section~\ref{sec:geom}), each evaluated at the effective extinction curve $\kh^{\rm eff}_\lambda$,
\begin{equation}
\begin{split}
  T_\lambda(t)={}&\left[1+\theta(t)\,\kh^{\rm eff}_\lambda\right]^{-m(t)/\theta(t)}\\
  &\times\left[1+\theta_{\rm bc}\,\kh^{\rm eff}_\lambda\right]^{-m_{\rm bc}(t)/\theta_{\rm bc}}.
\end{split}
  \label{eq:agemodel}
\end{equation}
With $\theta\to0$ in both layers, $\beta_{\rm age}=0$, and a step in place of the exponential decay of the birth-cloud column, Equation~(\ref{eq:agemodel}) reduces to the two-component model of \citet{Charlot_2000}. In this limit, the dust grain extinction curve takes the place of their $\lambda^{-0.7}$ effective absorption curve.
With gamma-distributed dust columns, every sightline crosses some dust. Sightlines without dust can be included with the general family of dust column distributions or with a mixture (Appendices~\ref{app:fam:mix} and~\ref{app:general}).

\subsection{Effect of the Parameters of the Laplace Dust Model and the SFH}\label{sec:parlist}

Figure~\ref{fig:params} shows how each parameter of the model and of the SFH changes the predicted attenuation curve.
The amount and the shape of the attenuation are coupled, since the sightlines with the highest optical depths become opaque in the UV first.
Thus, a larger mean dust column $m_0$ makes the predicted attenuation curve flatter, by an amount that depends on the relative width $\theta_0/m_0$.
A larger spread of the birth-cloud dust columns, $\theta_{\rm bc}/m_{\rm bc}$, also makes the attenuation curve flatter.
On the other hand, a larger $\beta_{\rm age}$ or $m_{\rm bc}$ places more dust in front of the young stars, which dominate the UV light, and steepens the attenuation curve in the UV.
Of the two parameters of the wavelength dependence, $\fC$ changes only the bump, and a larger $\eta$ steepens the attenuation curve due to the decrease of the albedo of the MW dust grains toward the UV.
The attenuation curve predicted by the model also depends on the SFH. The predicted curve is flatter after a recent burst of star formation than for an older SFH (SFH panel; Section~\ref{sec:sfh}).
We find that, with these parameters, the Laplace dust model can reproduce the shapes of 36 published empirical attenuation curves, with a median rms of 0.05 in $A_\lambda/A_V$ (Appendix~\ref{app:laws:curves}).

\subsection{Scattering Prior}\label{sec:etai}

\begin{figure}[t]
\centering\includegraphics[width=\columnwidth]{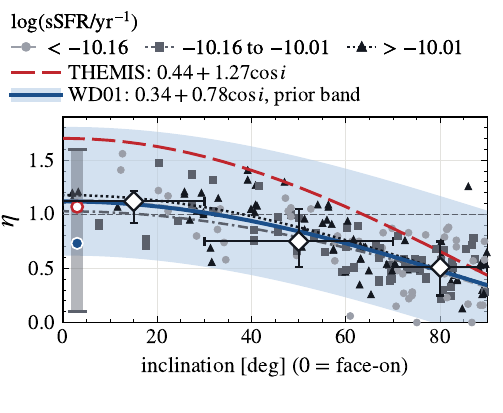}
\caption{Scattering index, fitted with the WD01 dust grain model to the normalized attenuation curve of each dust-attenuated TNG50-\textsc{SKIRT} image, against inclination.
Circles, squares, and triangles show the low, middle, and high thirds in sSFR (thin lines: their fits), and diamonds show the medians in inclination bins.
The solid line is the fit to all the images, the band spans the range of 90\% of the images, widened by the shifts between dust grain models, and the long-dashed line is the fit for the THEMIS dust grain model.
The gray strip is the range over all inclinations with the same shifts, 0.1--1.6, with the averages over inclination for WD01 (filled) and THEMIS (open); the thin dashed line is $\eta=1$.}\label{fig:atlas}
\end{figure}
For use in SED inference, we provide the range of $\eta$ fitted with the WD01 dust grain model to the normalized attenuation curve of each TNG50-\textsc{SKIRT} image (Figure~\ref{fig:atlas}).
We find that, in the low, middle, and high thirds of the galaxies in sSFR, the scattering index is larger than 1 for nearly face-on images and decreases toward edge-on inclinations.
This means that we can describe all the images with one relation, $\eta(i)=0.34+0.78\cos i$, and a band around it that spans the range of 90\% of the images and is widened by the shifts between dust grain models.
In Section~\ref{sec:atlas}, $\eta$ is fitted with the THEMIS dust grain model of the simulation and also determines the amplitude of the attenuation, whereas this relation describes only the normalized attenuation curves.
We note that this relation also applies only to the WD01 dust grains of the model, because the index fitted with the THEMIS dust grains is higher at every inclination (long-dashed line).
For individual-galaxy SED inference, we recommend this relation with its band when the inclination is known, and a flat prior over $\eta$ from 0 to 1.6 when the inclination is unknown (Appendix~\ref{app:etaband}).

\subsection{Computational Cost}\label{sec:compute}

The transmission multiplies the light of each SSP age separately. The attenuated SED is therefore still a sum over the stellar ages, weighted by the SFH (Equation~(\ref{eq:Lobs})).
The Laplace transform of the gamma distributions has a closed form, and thus the derivatives with respect to the dust parameters are also exact.
The closed form also makes the model fast enough to be calculated on the fly during SED inference.

We time the attenuation of the precomputed stellar light at each of 93 SSP ages and the sum over the ages, using JAX \citep{Bradbury_2021} on one CPU core of a MacBook Pro (Apple M4 Pro).
For comparison, we also time an empirical attenuation curve, which is that of \citet{Calzetti_2000} with a UV bump \citep{Kriek_2013} and a birth-cloud term for the stars younger than 10\,Myr \citep{Charlot_2000}.
The Laplace dust model takes 0.099\,ms for photometry in 12 bands and 1.9\,ms for a spectrum at $R=1000$, compared with 0.022\,ms and 0.33\,ms for the empirical attenuation curve.
One evaluation of $\chi^2$ with its gradient takes 1.8--2.7 times as long as that of $\chi^2$ alone.

For the photometry, we evaluate the transmission at eight wavelengths per band. Compared with an integral over the full spectrum, the median error at the limits of the ranges of Table~\ref{tab:params} is about 0.01\,mag, and the largest is 0.07\,mag in 12 bands and 0.09\,mag in 30 bands.
At the default $s_{\rm old}=0.05$, $R_\theta$ from Equation~(\ref{eq:Rtheta}) is below its lower limit of 0.01, and we adopt this limit, which changes the attenuation of star-forming galaxies by at most about 0.003\,mag.
In SED fitting codes that attenuate the full spectrum, the Laplace dust model adds more time, about 12\,ms for each set of dust parameters in CIGALE \citep{Boquien_2019}, and 3\,ms and 18\,ms for each photometric model in BAGPIPES \citep{Carnall_2018} and Prospector \citep{Johnson_2021b}, compared with the usual attenuation curve of each code.

%% file: tables/params.tex
{\setlength{\tabcolsep}{2.5pt}\renewcommand{\arraystretch}{1.15}
\begin{deluxetable}{llcc}
\tablewidth{\columnwidth}
\tabletypesize{\footnotesize}
\tablecaption{Default Values and Recommended Ranges of the Fiducial Model\label{tab:params}}
\tablehead{\colhead{} & \colhead{} & \colhead{Default} & \colhead{Recommended} \\ \colhead{Parameter} & \colhead{Meaning} & \colhead{value} & \colhead{range}}
\startdata
$m_0$ & column at 1\,Gyr & (0.42) & 0.01--10 \\
$\beta_{\rm age}$ & age slope & 0.05 & 0--0.3 \\
$\theta_0/m_0$ & relative width & 1.25 & 0.6--5.5 \\
$s_{\rm old}$ & old-star width & 0.05 & 0--1.8 \\
$m_{\rm bc}$ & birth-cloud column & 5.3 & 0.4--14 \\
$\theta_{\rm bc}/m_{\rm bc}$ & birth-cloud width & 0.75 & 0.3--1.9 \\
$\sigma_{\rm bc}$ (populations) & scatter of $\log_{10}m_{\rm bc}$ & 0.43 & 0.15--0.8 \\
$\fC$ & small carbon grains & 0.5 & 0--1 \\
$\eta$ & scattering index & 0.6 & 0--1.6 \\
\hline
\multicolumn{4}{c}{Fixed} \\
\hline
$t_{\rm bc}$ & birth-cloud time & 10\,Myr & \\
$f_{\rm lost}$ & lost ionizing photons & 0.3 & \\
$\khl$, $\omega_\lambda$ & grain model & WD01 MW & \\
\enddata
\end{deluxetable}
}

%% file: 5-calibration.tex
\section{Calibrating the Fiducial Model to Observed Attenuation Relations at \texorpdfstring{$\lowercase{z}\sim0$}{z\textasciitilde 0} and \texorpdfstring{$\lowercase{z}\sim1$}{z\textasciitilde 1}}\label{sec:calibration}

Here we compare the Laplace dust model, whose star--dust geometry is motivated by radiative transfer simulations (Section~\ref{sec:fiducial}), with observed attenuation relations at two epochs.
At $z\sim0$, we use the relation between $A_V$ and the far-UV to V-band attenuation ratio $S=A_{\rm FUV}/A_V$ (the $S$--$A_V$ relation).
At $z\sim1$, we use the dependence of the slope and the UV bump of the attenuation curve on the H$\alpha$ equivalent width.
We find that one star--dust geometry reproduces the main observed trends at both epochs.
We use the fits to provide default values and ranges of the parameters for SED inference.

\needspace{6\baselineskip}
\subsection{Data and Likelihood}\label{sec:data}\label{sec:local}\label{sec:kc}

At $z\sim0$, we fit the $S$--$A_V$ relation of \citet{Salim_2018} for the \textit{GALEX}-SDSS-\textit{WISE} Legacy Catalog (GSWLC).
The values of $S$ and $A_V$ in the catalog were derived from SED fits that include an infrared luminosity from \textit{WISE} mid-infrared photometry.
For the comparison, we calculate model SEDs with SFHs from UniverseMachine \citep{Behroozi_2019a}, pass them through a mock of the SED fits of the catalog, and add catalog errors.
In the likelihood, we compare the model and observed medians of $\log S$ in bins of $A_V$ and of $A_{\rm FUV}$.
The bump amplitudes of the catalog are compared with the model separately from the fit (Appendix~\ref{app:fitsetup:defaults}).

At $z\sim1$, \citet[hereafter KC13]{Kriek_2013} stacked the SEDs of galaxies at $0.5<z<2$ and found that the slope $\delta$ and the bump amplitude $E_b$ of the modified Calzetti form of \citet{Noll_2009} depend on the H$\alpha$ equivalent width $W_{{\rm H}\alpha}$.
KC13 measured the slopes and bump amplitudes from SED fits with an exponentially declining SFH, whereas for the model we fit the modified Calzetti form directly to the attenuation curve.
For all 22 stacks, we use one delayed-$\tau$ SFH sequence and one column $m_0$, and compare each stack with the model at the same $W_{{\rm H}\alpha}$.
We also fit the nebular-to-stellar reddening, the ratio of the nebular to the stellar color excess, measured by \citet{Reddy_2020}. 
The adopted errors are described in Appendix~\ref{app:fitsetup:like}.

\begin{figure*}[t]
\centering\includegraphics[width=\textwidth]{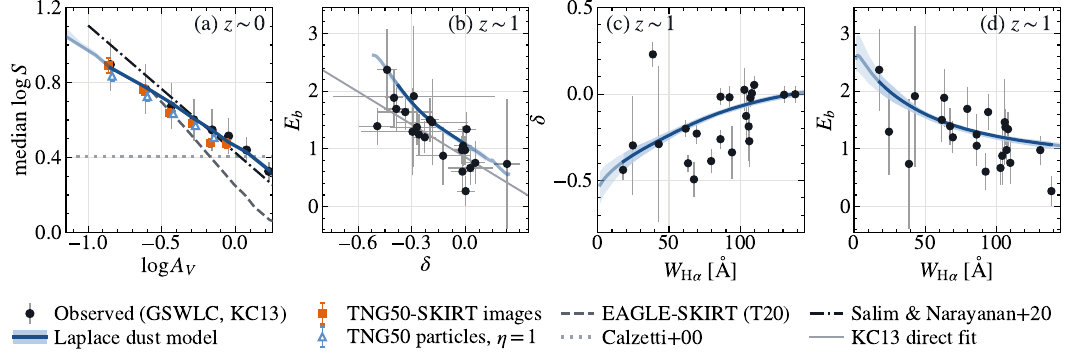}
\caption{
Observed attenuation relations compared with the calibrated Laplace dust model.
The line is the model at the default values of Table~\ref{tab:params}, and the band is its 16--84\% range over the posterior draws of the calibration of the fiducial model. Both are lighter outside the range of the fitted data.
(a) Median $\log S$ against $\log A_V$ at $z\sim0$ for GSWLC (circles; bars show the width of the 16--84\% range among the galaxies in each bin), with the TNG50-\textsc{SKIRT} images (squares) and the Laplace transform of their particle columns at $\eta=1$ (open triangles; bars on both show the bootstrap uncertainty of the median), EAGLE-\textsc{SKIRT} \citep{Trayford_2020}, the \citet{Calzetti_2000} attenuation curve, and the relation of \citet{Salim_2020}.
(b) Bump amplitude $E_b$ against slope $\delta$ for the KC13 stacks at $z\sim1$, with the direct fit of KC13 (gray solid line); the model has $\fC=0.5$ for all stacks.
(c, d) Slope and bump amplitude of the same stacks against the H$\alpha$ equivalent width $W_{{\rm H}\alpha}$.}\label{fig:local}
\end{figure*}

The fiducial model is calibrated on the two epochs together (Table~\ref{tab:fitvalues} in Appendix~\ref{app:fitsetup:values}).
The priors are flat for all the parameters except $\beta_{\rm age}$, for which we use a Gaussian prior with the median and spread of the TNG50 images ($0.05\pm0.075$; Appendix~\ref{app:columnstats}), truncated to 0--0.3.
We adopt this prior because the data do not distinguish the age dependence of the diffuse dust from the effect of the birth clouds.
The two epochs share the parameters of the diffuse dust and of the birth clouds, $\beta_{\rm age}$, $\theta_0/m_0$, $m_{\rm bc}$, and $\theta_{\rm bc}$ (reported as $\theta_{\rm bc}/m_{\rm bc}$), and the scattering index $\eta$.
This index is bounded to 0--1, the range of the three limits of Section~\ref{sec:eff}, because the observed relations average over inclination, whereas $\eta$ exceeds 1 only for nearly face-on galaxies.
The galaxy-to-galaxy scatter $\sigma_{\rm bc}$ of $\log m_{\rm bc}$ is fitted only at $z\sim0$.
The fitted $m_0$ is the mean dust column of the $z\sim1$ stacks, since this dust column varies over the $A_V$ bins at $z\sim0$ and is not fitted there.

The bump depends on the star--dust geometry as well as on $\fC$ (Section~\ref{sec:grains}), and the GSWLC galaxies and the stacked galaxies may be different galaxy populations.
We therefore fix $\fC$ to 0.5 in the calibration (Section~\ref{sec:defaults}).

\subsection{Comparison with the Observed Attenuation Relations}\label{sec:slopeav}\label{sec:stacks}

In Figure~\ref{fig:local}, we compare the calibrated model (line and band) with the observations. First, in panel (a), we compare it with the GSWLC $S$--$A_V$ relation over $A_V=0.1$--2.
The model reproduces the observed $S$--$A_V$ relation. The gradient $\dd\log S/\dd\log A_V$ of the $A_V$-bin medians is $-0.50$ in the data and $-0.51$ in the model.
The ratio $S$ falls with $A_V$ because a larger dust column produces a flatter attenuation curve (Section~\ref{sec:parlist}).
Three sources contribute similar amounts to the observed variance of $\log S$ at fixed $A_V$, namely the SED inference with catalog errors, the UniverseMachine SFHs (0.07\,dex intrinsic), and the galaxy-to-galaxy variations of the birth-cloud column (Appendix~\ref{app:fitsetup:scatter}).
The $S$--$A_V$ relation of the TNG50 images, which was not used in the fits, agrees with that of the local galaxies in the slope and, to about 0.05\,dex, in the ratio $S$ at fixed $A_V$.

In the KC13 stacks, the slope $\delta$ rises with $W_{{\rm H}\alpha}$ and the bump amplitude $E_b$ falls, and the calibrated model follows both observed trends (Figure~\ref{fig:local}c and d).
The calibrated model also has stronger bumps for steeper slopes, as observed (Figure~\ref{fig:local}b).
At a given slope, the predicted bump amplitude is higher than in most of the stacks, and higher than the direct fit of KC13 by 0.2--0.6.
In the model, $W_{{\rm H}\alpha}$ falls with age along the SFH sequence, which means that the stacks with the largest $W_{{\rm H}\alpha}$ have the youngest populations.

The rms of the 22 stacks about the calibrated model is 0.18 in $\delta$ and 0.43 in $E_b$, compared with median published errors of 0.06 and 0.35.
Part of this difference, which is mostly in the slope, may be stack-to-stack scatter that the published errors do not include.
The slopes also depend on the SFHs assumed in the SED fits.
In fits of the modified Calzetti form to the model SEDs of the stacks, the mean offset of the recovered slopes from those of the model attenuation curves is $+0.20$ with exponentially declining SFHs, $-0.01$ with the UniverseMachine SFHs at $z=1$, and $+0.01$ with the SFH known.
The mean offsets of the bump amplitudes are $-0.16$, $+0.35$, and $-0.16$ in the same order.
The calibration of the fiducial model on the two epochs together describes them about as well as separate fits of each epoch ($p=0.20$; Appendix~\ref{app:fitsetup:values}).

\subsection{Default Values and Ranges of the Dust Parameters}\label{sec:defaults}\label{sec:tng50}

In Table~\ref{tab:params}, we provide default values and recommended ranges of the parameters for SED inference.
The value of $m_0$ in parentheses is a reference value, since $m_0$ is always free in fits.
Most of the default values are the rounded best-fit values of the calibration of the fiducial model, obtained with $\beta_{\rm age}$ fixed at 0.05, the median of the TNG50 images. These values are close to the posterior medians of that calibration (Table~\ref{tab:fitvalues}).
For the abundance $\fC$, we choose 0.5, the middle of the range from 0 to 1.
For comparison, in radiative transfer models with the WD01 dust grain model, \citet{Seon_2016} reproduce the relation between slope and bump of KC13 with 30--40\% of the MW abundance of the bump carriers.
The default values should be used together as one set, because $\eta$, $m_{\rm bc}$, $\beta_{\rm age}$, and $\theta_0/m_0$ are correlated in the fit.

With these values, the youngest stars lie behind the largest columns, mostly from their birth clouds, and much older stars lie behind a nearly uniform screen.
The relative width $\theta_0/m_0=1.25$ (Appendix~\ref{app:columnstats}) and the scattering index $\eta=0.6$ both lie within the 16--84\% ranges of the TNG50 images.

The default old-star width, $s_{\rm old}=0.05$, is the simplest case, a uniform screen in front of the old stars.
In the TNG50 images, $s_{\rm old}$ is 1.15--1.80 (median 1.48), mainly because some of the old stars lie in the outskirts of the galaxy or in front of the dust.
The data used in the calibration are consistent with both 0.05 and this median when the other parameters are refitted (Appendix~\ref{app:fitsetup:values}).
In fits to single galaxies, we recommend fixing $s_{\rm old}$ to 0.05, with which the other default values were obtained, unless the old stars are of interest.

For the geometry parameters other than $m_0$ and $s_{\rm old}$, the recommended ranges are wider than the 16--84\% ranges of the posterior of the calibration and include them (Tables~\ref{tab:params} and~\ref{tab:fitvalues}).

%% file: 6-populations.tex
\section{Attenuation Curves of Galaxy Populations}\label{sec:populations}

Here we examine the diversity of galaxy attenuation curves predicted by the fiducial Laplace dust model.
We first vary only the SFH at the default star--dust geometry and then also vary the dust parameters and compare the model with radiative transfer simulations.
Lastly, we compare the predictions of the calibrated model with the observed IRX--$\beta_{\rm UV}$ relations.

\subsection{Dependence of the Attenuation Curve on the Star Formation History}\label{sec:sfh}

The attenuation curve depends on the SFH, since stars of different ages dominate the light at different wavelengths and lie behind different dust column distributions.
To isolate the effect of the SFH on the attenuation curve, we fix the dust parameters to the default values of Table~\ref{tab:params} with $\fC=1$. We then compare the attenuation curves predicted by the Laplace dust model for the SFHs of UniverseMachine galaxies at $z=0$ and for three parametric SFHs.
The UniverseMachine SFHs are those of 2633 galaxies that have formed more than $10^{9}\,{\rm M}_\odot$, without a selection in sSFR.
The three parametric SFHs are a constant SFR over the last 30\,Myr (a recent burst of star formation), a constant SFR over 10\,Gyr, and a delayed-$\tau$ SFH of age 10\,Gyr with $\tau_{\rm SF}=1$\,Gyr.
\begin{figure}[tbp]
\centering\includegraphics[width=\columnwidth]{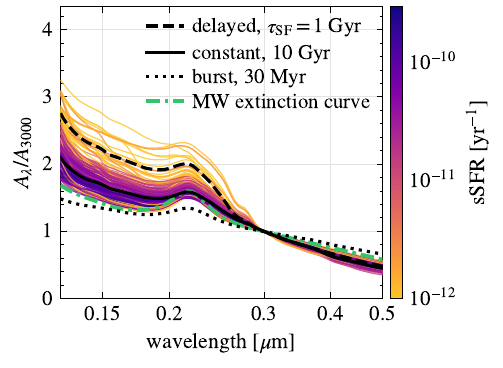}
\caption{Attenuation curves predicted by the Laplace dust model, normalized at 3000\,\AA, $A_\lambda/A_{3000}$ against wavelength, for different SFHs at fixed dust parameters.
The thin lines are the attenuation curves predicted by the Laplace dust model for 250 galaxies with UniverseMachine SFHs, colored by their sSFR, and the black lines are for three parametric SFHs.
The green dash-dotted line is the MW extinction curve (absorption and scattering) of the same dust grains.
}\label{fig:sfh}
\end{figure}

We find that the Laplace dust model predicts steeper attenuation curves for galaxies with lower sSFRs (Figure~\ref{fig:sfh}).
The far-UV light comes from young stars at all sSFRs, and the median $A_{1500}$ is 2.1\,mag both for sSFRs below $10^{-11}\,{\rm yr}^{-1}$ and for sSFRs above $10^{-10}\,{\rm yr}^{-1}$.
At low sSFRs, however, the optical light comes from old stars behind smaller dust columns, and the median $A_V$ is only 0.42\,mag, compared with 0.52\,mag at high sSFRs.
The attenuation curve is therefore steeper at low sSFRs, with a stronger bump relative to $A_{3000}$, although the dust grain properties are fixed.
In galaxies with a recent burst of star formation, on the other hand, the young stars dominate the light at all wavelengths, and the predicted attenuation curve is flatter due to the large dust columns of their birth clouds.

The SFH thus affects the attenuation curve mainly in quiescent galaxies and in galaxies with a recent burst of star formation.
For most star-forming galaxies, the effect is small. Among the galaxies with sSFRs above $10^{-11}\,{\rm yr}^{-1}$, $A_{1500}/A_{3000}$ is between 1.5 and 1.9 for 95\% of them, and larger differences require variations in the dust column (Section~\ref{sec:diversity}).

\subsection{Diversity of Attenuation Curves at Fixed Dust Grains}\label{sec:diversity}

In radiative transfer simulations, one assumed extinction curve can produce diverse attenuation curves due to the star--dust geometry \citep[hereafter N18]{Narayanan_2018a}.
To examine this diversity as predicted by the Laplace dust model, we adopt the same dust grains as N18, the WD01 Milky Way mixture ($\fC=1$), and sample the six free dust parameters over the recommended ranges of Table~\ref{tab:params} for the star-forming UniverseMachine galaxies of Section~\ref{sec:sfh} (Appendix~\ref{app:laws:sims}).
Since we sample the parameters independently over these ranges, the model galaxies show the range of possible attenuation curves predicted by the Laplace dust model.
\begin{figure}[tbp]
\centering\includegraphics[width=\columnwidth]{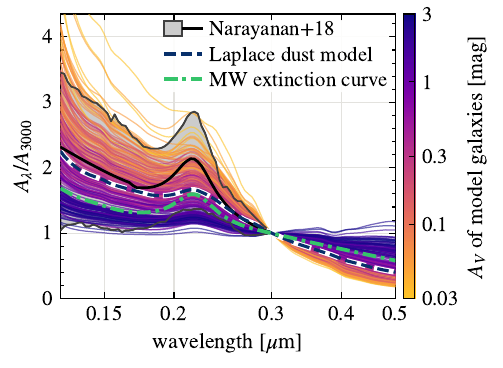}
\caption{Attenuation curves normalized at 3000\,\AA, $A_\lambda/A_{3000}$ against wavelength, for the WD01 Milky Way mixture ($\fC=1$) compared against \citet{Narayanan_2018a}.
The thin lines are the predicted attenuation curves of 250 individual model galaxies with different SFHs and dust parameters, colored by their $A_V$, and the dashed line is the model median.
The black line and gray band are the median and $\pm1\sigma$ range of the N18 galaxies at $z=0$, shown at wavelengths below 3000\,\AA.
The green dash-dotted line is the MW extinction curve (absorption and scattering) of the same dust grains.
}\label{fig:n18pop}
\end{figure}

We find that the attenuation curves predicted by the Laplace dust model range from nearly flat to much steeper than the extinction curve (Figure~\ref{fig:n18pop}).
This diversity is mostly due to the mean dust column $m_0$.
The SFHs alone produce only about a fifth of the 16--84\% range of the predicted attenuation curves.

The attenuation curves predicted for the model galaxies cover most of the $\pm1\sigma$ range of the N18 galaxies at $z=0$, from the MUFASA simulation \citep{Dave_2016}, including the steep slopes (gray band in Figure~\ref{fig:n18pop}).
The median $A_{2175}/A_{3000}$ predicted by the Laplace dust model is 1.7, and that of N18 is 2.1, which is close to the value for a uniform screen of these dust grains at $\eta=1$.
The value for the screen is higher than the 1.6 of the extinction curve in Figure~\ref{fig:n18pop}, because light is lost only through absorption at $\eta=1$.
The spread of columns between sightlines weakens the bump in the model even at $\eta=1$ (Appendix~\ref{res:bump}).
Thus, in both calculations, galaxies with the same dust grains can have different slopes and bumps, and such differences alone do not require different dust grains.

\needspace{4\baselineskip}
\subsection{The IRX--\texorpdfstring{$\beta_{\rm UV}$}{beta\_UV} Relation}\label{sec:irxb}

The IRX--$\beta_{\rm UV}$ relation depends on the attenuation curve and on which stellar populations heat the dust (Section~\ref{sec:irxbmath}).
For example, when the dust columns toward the young stars of a galaxy are larger than those toward its old stars, the galaxy can lie below the IRX--$\beta_{\rm UV}$ relation of a uniform dust screen (see \citealt{Kong_2004} for galaxies below the starburst relation of \citealt{Meurer_1999}).

\begin{figure}[t]
\centering\includegraphics[width=\columnwidth]{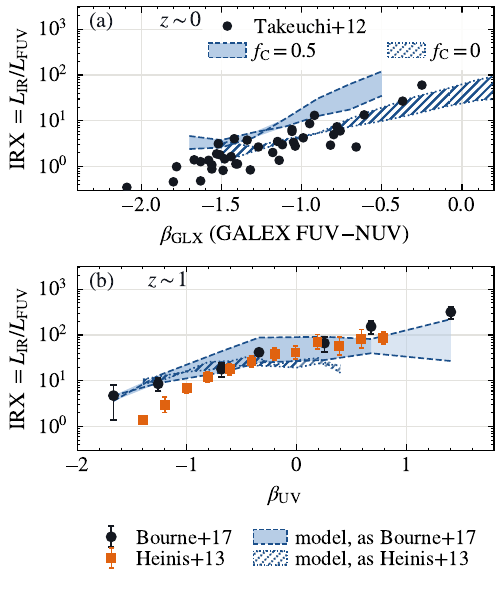}
\caption{The IRX--$\beta_{\rm UV}$ relation of the calibrated model at the default star--dust geometry compared with observations. These observations were not used in the fits. IRX is the ratio of the infrared luminosity to the far-UV luminosity $L_{\rm FUV}$, which is measured in the \textit{GALEX} FUV band in (a) and at about 1600\,\AA\ in (b). (a) At $z\sim0$, the starburst galaxies of \citet{Takeuchi_2012} (circles) and the medians of the model galaxies with the highest sSFRs, for $\fC=0.5$ (filled band) and $\fC=0$ (hatched band), against the UV slope $\beta_{\rm GLX}$ from the \textit{GALEX} FUV and NUV bands. (b) At $z\sim1$, the stacks of mass-selected galaxies of \citet{Bourne_2017} (circles; model: filled band) and of UV-selected galaxies of \citet{Heinis_2013} (squares; model: hatched band).
Each band spans the predictions of the calibrated model for two distributions of dust columns between galaxies.
The bands are paler where a bin holds fewer than 20 model galaxies.
}\label{fig:irxb}
\end{figure}

We compare the calibrated model with the observed IRX--$\beta_{\rm UV}$ data of local starburst galaxies \citep{Takeuchi_2012} and, at $z\sim1$, of stacks of mass-selected galaxies \citep{Bourne_2017} and of UV-selected galaxies \citep{Heinis_2013} (Figure~\ref{fig:irxb}). These observations were not used in the calibration. We select and average the model galaxies to approximate each data set (Appendix~\ref{app:laws:irxb}).

The variation of the dust column between galaxies is not constrained by the fits. We therefore assume either a narrow distribution of dust columns about the default $m_0$ or a broad uniform distribution, and the model bands span the predictions for these two distributions.
At $z\sim0$, we also show the calibrated model without the small carbonaceous dust grains that produce the bump ($\fC=0$), because the bump lies in the \textit{GALEX} NUV band and changes $\beta_{\rm UV}$.

We find that the starburst galaxies of \citet{Takeuchi_2012} agree with the calibrated model when the bump is weak ($\fC=0$).
For $\fC=0$, their median IRX in bins of $\beta_{\rm UV}$ at $-1.6<\beta_{\rm UV}<-0.6$ is inside the band of the calibrated model or at most 0.05\,dex below it, whereas for $\fC=0.5$, the medians are 0.21--0.42\,dex below the band.
The agreement for a weak bump is consistent with the absence of the 2175\,\AA\ feature in the attenuation curves of local starburst galaxies, which can be due to either the dust grains or the geometry \citep{Calzetti_1994}.
At $z\sim1$, the model agrees with most of the mass-selected sample of \citet{Bourne_2017}. The model band overlaps the error bars of five of the seven points, and is at most 0.11\,dex below the error bars of the other two.
The UV-selected stacks of \citet{Heinis_2013} follow a steeper relation than the calibrated model, and at $-1.5<\beta_{\rm UV}<-0.9$ they are 0.36--0.78\,dex below the band of the calibrated model.

%% file: 7-inference.tex
\section{SED Inference with the Laplace Dust Model}\label{sec:inference}

Here we apply the Laplace dust model to the SEDs of single galaxies.
We first use a Fisher analysis to predict which of the dust parameters can be constrained with photometry and spectroscopy, and then fit the observed photometry of NGC 628.

\begin{figure*}[t]
\centering\includegraphics[width=0.95\textwidth]{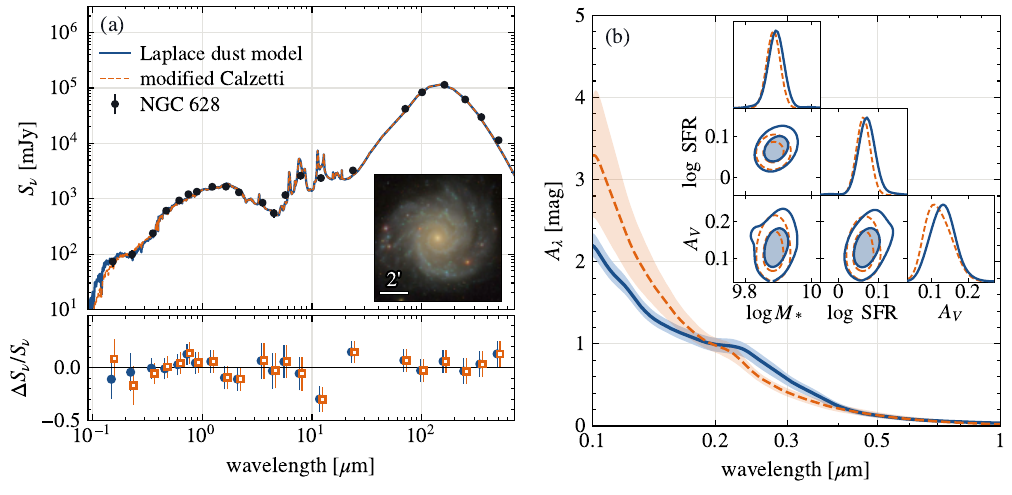}
\caption{
CIGALE fits of NGC 628 with the Laplace dust model (solid blue) and the modified Calzetti form (dashed orange).
(a) Photometry (black points), best-fit SEDs without nebular emission, and residuals $(S_{\nu,{\rm obs}}-S_{\nu,{\rm model}})/S_{\nu,{\rm obs}}$, with an SDSS color image of the galaxy \citep[inset;][]{Abdurrouf_2022_SDSSDR17}; (b) attenuation curves with their 16--84\% ranges (bands), and the posteriors of the stellar mass, SFR, and $A_V$ with 68\% and 95\% contours (inset; mass in ${\rm M}_\odot$, SFR in ${\rm M}_\odot\,{\rm yr}^{-1}$, $A_V$ in mag).}\label{fig:ngc628}
\end{figure*}

\subsection{Constraints on the Dust Parameters from Photometry and Spectroscopy}\label{sec:freefix}

We predict the constraints on the seven dust parameters for a mock galaxy at $z\sim1$ with the default values, $A_V=0.8$, and a stellar mass of $10^{10}\,{\rm M}_\odot$, using wide flat priors (Appendix~\ref{app:fisher}).
We consider photometry, the IR luminosity, the Balmer lines, and spectra at a resolution of $R=100$ and $R=1000$.

\input{tables/freefix.tex}

Table~\ref{tab:freefix} shows the ratio of the posterior to the prior standard deviation for each parameter, and we consider a parameter to be constrained when this ratio is at most one half (bold).
We find that photometry alone constrains only the mean dust column $m_0$, and the IR luminosity tightens this constraint.
The Balmer lines add the two birth-cloud parameters, $m_{\rm bc}$ and $\theta_{\rm bc}/m_{\rm bc}$.
A spectrum at $R=100$ with these lines constrains $\fC$ as well, whereas $\theta_0/m_0$ and $\eta$ are constrained only at $R=1000$.
Within the narrower ranges of Table~\ref{tab:params}, fewer parameters are constrained (Appendix~\ref{app:fisher:biases}).

With photometry and the IR luminosity, the model constrains $A_V$ about as tightly as the modified Calzetti form, with physical parameters instead of an empirical slope and bump (Appendix~\ref{app:fisher:biases}).
From photometry alone, and with priors of the same width over $A_V$, its constraint is weaker because the model allows more shapes of the attenuation curve.

We therefore recommend always leaving $m_0$ free, since it determines $A_V$, and leaving the other parameters free when the data constrain them.
We also recommend leaving $\beta_{\rm age}$, $\theta_0/m_0$, and $\eta$ free when the data do not constrain them, because fixing them can bias the SFR or make its error too small.
For broadband photometry, $\fC$ can be fixed to 0.5, and without Balmer lines, the two birth-cloud parameters can also be fixed to the values of Table~\ref{tab:params}.
In fits to mock photometry from the UV to the near-infrared, the SFR is too low by 0.40\,dex on average when only $m_0$ is free.
The minimal set of free dust parameters is $m_0$, $\beta_{\rm age}$, and $\theta_0/m_0$, with which the average offset is about 0.01\,dex or less, with or without infrared data (Appendix~\ref{app:fisher:biases}).
When $\eta$ is also free, the average offset stays within 0.03\,dex, and the SFR error matches the scatter when the infrared data are included.
Without UV photometry, the constraint on the SFR comes mainly from the infrared data.

For all the parameters that are not fixed, we recommend flat priors over the ranges of Table~\ref{tab:params}, in the logarithm for $m_0$, $\theta_0/m_0$, $m_{\rm bc}$, and $\theta_{\rm bc}/m_{\rm bc}$.
The medians of unconstrained parameters depend on these priors and should not be interpreted as measurements.

\subsection{Example Fit of NGC 628 with CIGALE}\label{sec:ngc628}

We fit the integrated photometry of NGC 628 with the Laplace dust model in CIGALE \citep{Boquien_2019}.
For this nearby, nearly face-on, star-forming spiral galaxy, we use the photometry of \citet{Dale_2017} in 22 bands from the \textit{GALEX} far-UV to 500\,$\mu$m, corrected for Galactic extinction, at a distance of 7.2\,Mpc (Figure~\ref{fig:ngc628}). We add 10\% of the flux in quadrature to the catalog errors.
We perform two fits with the same SFH, stellar population, and dust emission models, one with the Laplace dust model and one with the modified Calzetti form of \citet{Noll_2009}.
In the fit with the Laplace dust model, $m_0$, $\eta$, $\beta_{\rm age}$, $\theta_0/m_0$, $\fC$, and $m_{\rm bc}$ are free over the ranges of Table~\ref{tab:params}, with $m_0$ up to 2.5, and $\theta_{\rm bc}/m_{\rm bc}$ and $s_{\rm old}$ are fixed to their default values.
Compared with the set recommended in Section~\ref{sec:freefix} for broadband photometry, $\fC$ and $m_{\rm bc}$ are also left free, to show which parameters the photometry constrains.
The Laplace dust model fits the UV to far-infrared photometry slightly better than the modified Calzetti form, with a best-fit $\chi^2$ of 14.9 compared with 16.3 for the 22 bands.
The two fits agree within the errors on the stellar mass ($(7.8\ {\rm and}\ 7.7)\times10^{9}\,{\rm M}_\odot$), the SFR (1.18 and 1.15\,${\rm M}_\odot\,{\rm yr}^{-1}$), and $A_V$ ($0.13\pm0.03$ and $0.12\pm0.03$\,mag).

The photometry with the infrared emission favors low diffuse dust columns $m_0$ in NGC 628.
The posterior of $\log_{10}m_0$ has 0.41 times the standard deviation of its prior, with 21\% of its weight at the lowest value of the range, $m_0=0.01$.
In the Fisher analysis of Section~\ref{sec:freefix}, $m_0$ is likewise the parameter that photometry with the infrared emission constrains.
The other dust parameters follow their priors more closely, with ratios of 0.81 for $\log_{10}m_{\rm bc}$ and 0.91--1.00 for $\eta$, $\beta_{\rm age}$, $\log_{10}(\theta_0/m_0)$, and $\fC$.
With one band on the UV bump, the \textit{GALEX} near-UV band, $\fC$ follows its prior, and a spectrum at $R=100$ with the Balmer lines is predicted to constrain it.
In the \textit{GALEX} far-UV band, at 0.15\,$\mu$m, $A_\lambda$ is 1.23 (1.15--1.31)\,mag for the Laplace dust model and 1.53 (1.33--1.77)\,mag for the modified Calzetti form.
The 16--84\% ranges of $A_\lambda$ of the two fits overlap between 0.1 and 1\,$\mu$m except at 0.10--0.15 and 0.24--0.33\,$\mu$m (Figure~\ref{fig:ngc628}b). The attenuation curve of the modified Calzetti form is higher in the first of these ranges, and that of the Laplace dust model is higher in the second.

%% file: tables/freefix.tex
{\setlength{\tabcolsep}{4pt}
\begin{deluxetable}{lccccc}
\tabletypesize{\footnotesize}
\tablewidth{\columnwidth}
\tablecaption{Ratio of the Posterior to the Prior Standard Deviation of Each Dust Parameter. Values of 0.5 or less are in bold.\label{tab:freefix}}
\tablehead{\colhead{} & \multicolumn{3}{c}{Photometry} & \multicolumn{2}{c}{Spectrum + Balmer} \\ \cmidrule(lr){2-4} \cmidrule(lr){5-6} \colhead{Parameter} & \colhead{alone} & \colhead{+ $L_{\rm IR}$} & \colhead{+ Balmer} & \colhead{$R=100$} & \colhead{$R=1000$}}
\startdata
$m_0$ & \textbf{0.40} & \textbf{0.10} & \textbf{0.33} & \textbf{0.16} & \textbf{0.08} \\
$\beta_{\rm age}$ & 0.95 & 0.94 & 0.92 & 0.84 & 0.58 \\
$\theta_0/m_0$ & 0.85 & 0.84 & 0.69 & 0.56 & \textbf{0.40} \\
$m_{\rm bc}$ & 0.90 & 0.87 & \textbf{0.45} & \textbf{0.15} & \textbf{0.05} \\
$\theta_{\rm bc}/m_{\rm bc}$ & 0.72 & 0.72 & \textbf{0.34} & \textbf{0.15} & \textbf{0.09} \\
$\fC$ & 0.73 & 0.71 & 0.69 & \textbf{0.36} & \textbf{0.18} \\
$\eta$ & 0.89 & 0.88 & 0.85 & 0.70 & \textbf{0.45} \\
\enddata
\end{deluxetable}
}

%% file: 8-discussion.tex
\section{Discussion}\label{sec:discussion}

In this section, we discuss the implications of the proposed formulation.

\subsection{Fitting Individual Galaxies}\label{sec:whatsets}

For individual galaxies, the dust attenuation can be calculated on the fly, starting from the extinction curve and a parametrized star--dust geometry (Section~\ref{sec:compute}).
The dust model presented here can be easily implemented in the SED fitting codes CIGALE \citep{Boquien_2019}, BAGPIPES \citep{Carnall_2018}, and Prospector \citep{Johnson_2021b}.
For each of these codes, the \texttt{laplace-dust} repository provides a module and a tutorial notebook.

The code is mainly implemented in \texttt{numpy} \citep{Harris_2020}, but can also be used with \texttt{jax} \citep{Bradbury_2021}, allowing fast gradient-based inference, also on GPUs.
Therefore, the best-fit dust parameters can be found rapidly with gradient-based optimization like L-BFGS \citep{Liu_1989}, or posteriors can be sampled efficiently with Hamiltonian Monte Carlo or the No U-Turn Sampler \citep{Neal_2011,Hoffman_2014}.
Posteriors can also be sampled with amortized simulation-based inference \citep{Hahn_2022,Wang_2023,Harvey_2026} by rapidly generating more physically motivated training sets using the model.
The Bayesian SED inference code \textsc{tengri} (S.~Cooray et al., in preparation) will provide these inference methods natively with the Laplace dust model.

\subsection{Forward Modeling of Galaxy Populations}\label{sec:popfwd}

In population forward models, including pop-cosmos \citep{Alsing_2024,Thorp_2025}, GalSBI \citep{Fischbacher_2025a,Tortorelli_2025}, and Diffsky \citep{Alarcon_2023,Alarcon_2026,BeltzMohrmann_2026}, the distributions of the galaxy population can be defined directly in terms of the dust column distribution, dust grain properties, and scattering index distribution of the mock galaxies.
Similarly to making the training sets, the low computational cost allows applying this more physical dust attenuation to the mock catalogs of whole surveys, without radiative transfer.

Since the parameters are physical, their distributions can also depend on galaxy properties.
The SFR and the stellar mass can be related to the star--dust geometry parameters of the Laplace dust model \citep[e.g.,][]{Salim_2018}.
Inclination measurements and other morphological properties, such as the concentration, asymmetry, and smoothness (CAS) parameters, can be connected to the parameters of the Laplace dust model \citep{Conselice_2003}.

\subsection{Measuring the Extinction Curve}\label{sec:extensions}

Here we discuss the possibility of constraining the extinction curve from attenuated galaxies with the Laplace transform formulation. In this formulation, the extinction curve depends only on the dust grains, and the dust column distributions depend only on the star--dust geometry.
The transmission always decreases as the opacity increases. Thus, for a given SFH and dust column distributions, only one value of the effective extinction curve corresponds to the transmission at each wavelength.
In addition, we find that the attenuation curve of stars of one age is never steeper than the effective extinction curve (Appendix~\ref{res:bounds}), and thus provides a lower limit on the steepness of the effective extinction curve.
The extinction curve of the Laplace dust model has one free parameter, $\fC$, which we predict to be constrained by a spectrum with the Balmer lines.

We can also measure the extinction curve of a galaxy population with a hierarchical fit to many galaxies.
In such a fit, the galaxies at a given redshift or in a given population are assumed to share one extinction curve, while each galaxy has its own star--dust geometry and SFH.
Since the galaxies have different star--dust geometries but the same extinction curve, this fit would constrain the extinction curve more tightly than a fit to a single galaxy.
Fits to galaxy populations across redshift and properties will constrain the time evolution and galaxy property dependence of the extinction curve, and therefore the dust grain properties.

Infrared observations also help break degeneracies between the extinction curve and the geometry.
The bump amplitude depends on both $\fC$ and the spread of the columns (Appendix~\ref{res:bump}), whereas the PAH emission relative to the total IR luminosity \citep[e.g.,][]{Draine_2007a} depends mainly on $\fC$. The bump amplitude and the PAH emission are observed to correlate \citep{Shivaei_2022,Arriscado_2026,Battisti_2025}.
For the star--dust geometry, the mean dust column $m_0$ corresponds to a dust surface density along the sightlines toward stars of 1\,Gyr (Equation~(\ref{eq:sigmadust})).
Dust masses per unit area from far-infrared or submillimeter emission thus constrain $m_0$ and $\eta$ together, independently of the UV, if the inclination of the galaxy and the position of the stars within the dust layer are known.

The extinction curve can also be measured directly along a single sightline, where there is no spread of columns and the attenuation curve is the extinction curve itself ($\eta=0$).
At high redshift, such measurements use the afterglows of long gamma-ray bursts, whose intrinsic spectrum is a power law or a broken power law \citep{Zafar_2011,Corre_2018,Rakotondrainibe_2024}.

\needspace{4\baselineskip}
\subsection{Dust Attenuation at High Redshift}\label{sec:highz}

As described above, the stars of each age are attenuated separately in the Laplace dust model. Thus, the Laplace dust model predicts flatter attenuation curves for galaxies with younger stars, even with the same dust grains and star--dust geometry (Section~\ref{sec:sfh}).
The attenuation curves observed at high redshift are also measured to be flatter \citep{Markov_2025,Markov_2025a,Shivaei_2026}. Fits with the Laplace dust model can show how much of this flattening is due to stellar populations that are younger on average and how much is due to changes in the dust grains and the star--dust geometry.
The dust columns inferred from these fits also predict the infrared luminosity and the IRX (Section~\ref{sec:irxbmath}). The predicted infrared luminosity and IRX can be compared with ALMA observations at $z>4$ for an assumed dust temperature \citep{Fudamoto_2020,Bowler_2024}.
Observed infrared emission above the infrared luminosity predicted by the Laplace dust model could indicate star formation that is hidden in the UV \citep{Ferrara_2022}.

\subsection{Extensions of the Laplace Dust Model}\label{sec:limitations}

Since the star--dust geometry and the dust grains are separate inputs of the formulation, each part of the Laplace dust model can be extended without changing the other.
A different star--dust geometry only requires another column distribution in place of the gamma distribution based parametrization, and the transmission has a closed form for many distributions (Table~\ref{tab:families}).
The formulation can also use any extinction curve and albedo for the dust grain model.
With additional flexibility for the dust grain size distribution, the Laplace dust model could also describe the steeper UV rise of the SMC-bar extinction curve.
The Laplace transform formulation also applies to a general case of dust grain properties that differ between stellar ages and sightlines (Appendix~\ref{app:vary}).
The extinction curve can then be calculated during the inference with dust grain evolution models \citep{Asano_2014,Hirashita_2020,Nishida_2022,Kano_2026} from the enrichment history inferred with SED models such as \textsc{ProSpect} \citep{Robotham_2020,Thorne_2022}.
In this way, the dust attenuation inferred from the SEDs of galaxies can be related to the production and growth of dust grains, which complements the constraints from dust masses \citep{Burgarella_2020,Schneider_2024}.

%% file: 9-conclusions.tex
\section{Summary and Conclusions}\label{sec:conclusions}

In this work, we present a Laplace transform formulation of galaxy dust attenuation. The following summarizes the main results and conclusions from this work.

\begin{enumerate}
\item We show that complex star--dust geometry effects for dust attenuation in galaxies can be represented by an age-dependent distribution of dust optical depths toward the stars of each age. Then, the fraction of the light from stars of each age that escapes to the observer is written as the Laplace transform of the dust optical depth distribution. This Laplace transform has a closed form for many geometries. The transmission then is applied to stars at each stellar age. This allows us to model the galaxy dust attenuation by a complex star--dust geometry in about 0.1\,ms for photometry and 2\,ms for a spectrum at $R=1000$.

\item The dust grain properties determine the extinction curve, which provides the wavelength dependence of the transmission.
Scattering effects are treated as an effective absorption with one scattering index that determines the effective extinction curve.
The wavelength dependence of the scattering comes from the albedo of the dust grains.

\item We validate the Laplace formulation with the TNG50-\textsc{SKIRT} radiative transfer simulations. Using the dust columns of the simulation and no free parameters, we find that the Laplace formulation reproduces the attenuation in the TNG50-\textsc{SKIRT} images with an rms of 0.11\,mag from the far-UV to the near-infrared, and 0.09\,mag in the optical and near-infrared. Once the dust columns are provided, the attenuation calculation with the Laplace formulation takes tens of milliseconds per image.

\item One star--dust geometry motivated by simulations reproduces the main observed trends of dust attenuation at $z\sim0$ and $z\sim1$.
The calibrated model is also consistent with the observed IRX--$\beta_{\rm UV}$ relation of mass-selected galaxies at $z\sim1$, which was not used in the fits.
We provide default values and priors for the parameters of the Laplace dust model for SED inference.

\item At fixed dust grain properties and star--dust geometry, the Laplace dust model predicts steeper attenuation curves at low sSFRs and flatter attenuation curves after a recent burst of star formation.

\item The low computational cost allows population-level forward models to include more physical dust attenuation without prohibitively expensive simulations. The distributions of the dust parameters can be defined directly in terms of the dust column distributions, dust grain properties, and scattering index of the mock galaxies.

\end{enumerate}

\section*{Data and Code Availability}

The code is available in the \texttt{laplace-dust} repository (\coderepo{}) and can be installed with \texttt{pip install laplace-dust}.
The repository also includes tutorial notebooks and the scripts and data for the figures of this paper.
In addition, the repository provides plug-in modules to popular SED fitting codes such as CIGALE, BAGPIPES, and Prospector for ease of use.
To build intuition, readers are encouraged to use the Laplace Dust Explorer (\explorerurl), an interactive tool with versions of key figures and additional visualizations.
The calculations use the \textsc{FSPS} SSPs and standard filter curves, optical constants from the optool distribution \citep{Dominik_2021}, Mie efficiencies from \texttt{miepython}, and dust grain model tables from \texttt{dust\_extinction} \citep{Gordon_2024a}.
The SSP spectra are also available at \url{https://halos.as.arizona.edu/suchethacooray/ssp-spectra/}, including the MIST C3K Chabrier grid used here (\texttt{fsps\_mist\_c3k\_a\_chabrier.h5}).

%% file: 99-appendix.tex
\section{Symbols}\label{app:symbols}
Table~\ref{tab:symbols} lists the symbols used in more than one section, grouped by topic, each with the place where it is defined; the other symbols are defined where they are used.

\input{appendix/A-symbols.tex}
\setcounter{equation}{0}
\input{appendix/B-proofs.tex}
\setcounter{equation}{0}
\input{appendix/C1-families.tex}
\input{appendix/C2-general-family.tex}
\setcounter{equation}{0}
\section{Dust Grains and Varying Extinction Curves}\label{app:grainsvary}
\input{appendix/D1-wd01.tex}
\input{appendix/D2-varying-curves.tex}
\setcounter{equation}{0}
\section{Radiative Transfer Calculations}\label{app:rttests}
\input{appendix/E1-mc-scattering.tex}
\input{appendix/E2-tng50-skirt.tex}
\setcounter{equation}{0}
\section{Setup of the Fits}\label{app:fitsetup}
\input{appendix/F1-fit-setup.tex}
\setcounter{equation}{0}
\section{Constraints of the Data on the Dust Parameters}\label{app:fisher}
\input{appendix/G-fisher.tex}
\setcounter{equation}{0}
\section{Comparisons for Galaxy Populations}\label{app:laws}
\input{appendix/H-populations.tex}

%% file: appendix/A-symbols.tex
{\setlength{\tabcolsep}{6pt}\renewcommand{\arraystretch}{0.98}
\begin{deluxetable*}{lll}
\tablewidth{\textwidth}
\tabletypesize{\normalsize}
\tablecaption{Symbols Used in More than One Section\label{tab:symbols}}
\tablehead{\colhead{Symbol} & \colhead{\makebox[5.08in]{Meaning}} & \colhead{Defined in}}
\startdata
\multicolumn{3}{c}{Extinction and scattering} \\
\hline
$\kappa_V$ & dust opacity at V per unit dust mass & Section~\ref{sec:rt} \\
$\khl$ & extinction curve, $\kappa_\lambda/\kappa_V$ & Section~\ref{sec:rt} \\
$\omega_\lambda$ & albedo, the fraction of the extinction that is scattering & Section~\ref{sec:rt} \\
$g_\lambda$ & asymmetry parameter, the mean cosine of the scattering angle & Section~\ref{sec:eff} \\
$\eta$ & scattering index, the power of $1-\omega_\lambda$ in the effective opacity & Section~\ref{sec:eff} \\
$\kh^{\rm eff}_\lambda$ & effective extinction curve, $\kappa_\lambda(1-\omega_\lambda)^\eta$ normalized at V & Equation~(\ref{eq:eta}) \\
$\eta(i)$ & scattering index at inclination $i$ ($i=0$ is face-on), $\eta_0+\eta_1\cos i$ & Sections~\ref{sec:atlasresults}, \ref{sec:etai} \\
$\fC$ & abundance of the PAH and very small carbonaceous dust grains relative to the MW & Section~\ref{sec:grains} \\
$R_V$ & ratio of total to selective extinction, $A_V/(A_B-A_V)$ & Section~\ref{sec:grains} \\
\hline
\multicolumn{3}{c}{Columns and geometry} \\
\hline
$\tau_V$ & column, the V-band optical depth of the dust along one sightline & Section~\ref{sec:rt} \\
$\tau_{V,{\rm ext}}$ & V-band extinction optical depth, with $\tau_V=(1-\omega_V)^\eta\,\tau_{V,{\rm ext}}$ & Section~\ref{sec:eff} \\
$P(\tau_V\,|\,t)$ & distribution of the columns toward stars of age $t$ & Section~\ref{sec:rt} \\
$T_\lambda(t)$ & transmission, the fraction of the light of stars of age $t$ that escapes & Equation~(\ref{eq:T}) \\
$\teff_\lambda$ & effective optical depth, $-\ln T_\lambda(t)$ & Equation~(\ref{eq:A}) \\
$\avg{\tau_V}$, $m$ & mean column, written $m$ for the gamma distribution & Sections~\ref{sec:geom}, \ref{sec:params} \\
$\theta$ & clump depth, ${\rm Var}(\tau_V)/\avg{\tau_V}$ for the gamma distribution & Section~\ref{sec:geom} \\
$\alpha$ & index of the spectrum of clump depths ($\alpha=0$ is the gamma distribution) & Section~\ref{sec:geom} \\
$\fu$ & unobscured fraction, the fraction of the light at zero column & Section~\ref{sec:geom} \\
$\tau_0$ & V-band column scale of a screen, slab, or sphere & Section~\ref{sec:geom} \\
\hline
\multicolumn{3}{c}{Parameters of the fiducial model} \\
\hline
$m_0$ & mean column of the diffuse dust toward stars of age 1\,Gyr & Equation~(\ref{eq:mt}) \\
$\beta_{\rm age}$ & age slope, the power-law index of the mean column $m(t)$ & Equation~(\ref{eq:mt}) \\
$\theta_0/m_0$ & relative width, the clump depth $\theta_0$ of the youngest stars in units of $m_0$ & Equation~(\ref{eq:thetat}) \\
$R_\theta$ & ratio of the old-star to the young-star clump depth, $\theta_{\rm old}/\theta_0$ & Equation~(\ref{eq:thetat}) \\
$s_{\rm old}$ & old-star width, $s_{\rm old}^2=\theta_{\rm old}/m_0$, 0.05 by default & Equation~(\ref{eq:Rtheta}) \\
$m_{\rm bc}$ & mean birth-cloud column of the youngest stars & Equation~(\ref{eq:mbct}) \\
$t_{\rm bc}$ & e-folding time of the birth-cloud column, fixed at 10\,Myr & Equation~(\ref{eq:mbct}) \\
$\theta_{\rm bc}/m_{\rm bc}$ & birth-cloud relative width, the clump depth $\theta_{\rm bc}$ in units of $m_{\rm bc}$ & Section~\ref{sec:params} \\
$\sigma_{\rm bc}$ & galaxy-to-galaxy scatter of $\log m_{\rm bc}$ at $z\sim0$ (dex) & Section~\ref{sec:data} \\
\hline
\multicolumn{3}{c}{Stellar populations} \\
\hline
$\psi(t)$ & star formation history (SFH) at lookback time $t$ & Equation~(\ref{eq:Lobs}) \\
$\tau$, $\tau_{\rm SF}$ & e-folding time of a delayed-$\tau$ SFH, not an optical depth & Section~\ref{sec:sfh} \\
$f_{\rm lost}$ & fraction of the ionizing photons absorbed by dust in H\,\textsc{ii} regions & Section~\ref{sec:irxbmath} \\
\hline
\multicolumn{3}{c}{Observables} \\
\hline
$A_\lambda$, $A_V$ & attenuation at wavelength $\lambda$ and in the V band (mag) & Equation~(\ref{eq:Adef}) \\
$\delta$ & slope of an empirical attenuation curve relative to the Calzetti law & Section~\ref{sec:intro} \\
$E_b$ & amplitude of the 2175\,\AA\ bump & Section~\ref{sec:intro} \\
$S$ & far-UV to V-band attenuation ratio, $A_{\rm FUV}/A_V$ & Section~\ref{sec:calibration} \\
$W_{{\rm H}\alpha}$ & H$\alpha$ equivalent width & Section~\ref{sec:kc} \\
$L_{\rm abs}$ & luminosity absorbed by the dust longward of 912\,\AA & Equation~(\ref{eq:labs}) \\
IRX & infrared excess, $L_{\rm IR}/(\lambda L_\lambda^{\rm obs})_{1600}$ & Section~\ref{sec:irxbmath} \\
$\beta_{\rm UV}$ & UV slope at 1600\,\AA & Section~\ref{sec:irxbmath} \\
$B$ & energy factor, $L_{\rm IR}$ relative to the light removed at 1600\,\AA & Equation~(\ref{eq:irxb-B}) \\
\enddata
\end{deluxetable*}
}

%% file: appendix/B-proofs.tex
\section{Properties of the Laplace Transform}\label{app:proofs}

Here we present properties of the attenuation curve of stars of one age that are valid for any dust column distribution at fixed dust grain properties.
They describe how a spread of dust columns changes the slope and the 2175\,\AA\ bump, and why the attenuation in the near-infrared depends only on the mean dust column.
Throughout this appendix, $\khl$ is the effective extinction curve $\kh^{\rm eff}_\lambda$ of Equation~(\ref{eq:eta}), which is the extinction curve itself for $\eta=0$.

\subsection{Steepness Limit for a Single Age Population}\label{res:bounds}

Let us consider how steep the attenuation curve of stars of one age can be for a given extinction curve.
For a uniform screen, all of the light passes through the same dust column, and thus the attenuation curve is the extinction curve itself.
However, for any spread of dust columns, the light behind the largest dust columns is lost first as the opacity increases toward the UV, and the attenuation curve is therefore flatter than the extinction curve.
For a population with some obscured light ($A_V>0$), we can write this result as lower and upper limits on the normalized attenuation curve,
\begin{equation}
\begin{aligned}
  1\le\frac{A_\lambda}{A_V}\le\khl&\quad(\khl\ge1),\\
  \khl\le\frac{A_\lambda}{A_V}\le1&\quad(\khl\le1).
\end{aligned}
  \label{eq:bounds}
\end{equation}
The attenuation curve thus lies between the extinction curve and an attenuation that does not depend on wavelength, $A_\lambda/A_V=1$.
An observed attenuation curve of stars of one age is therefore a lower limit on the steepness of the effective extinction curve (Section~\ref{sec:extensions}).

These limits are guaranteed by H\"older's inequality, which implies that the effective optical depth $\teff=-\ln T$ is a concave function of the opacity $\kh$.
This means that, for a spread of dust columns, the effective optical depth increases more slowly than the opacity, because the sightlines with the largest dust columns become opaque first.
Since $\teff=0$ at zero opacity, the ratio $\teff/\kh$ does not increase with $\kh$, while $\teff$ itself does, and we obtain Equation~(\ref{eq:bounds}) by comparing both with their values at V, where $\kh=1$.

A uniform screen thus has the steepest attenuation curve when normalized at V \citep{Fischera_2005}.
For a given mean dust column $\avg{\tau_V}$, a uniform screen also has the highest attenuation, since the effective optical depth is at most the mean optical depth, $\teff(\kh)\le\kh\,\avg{\tau_V}$, in agreement with earlier work \citep{Varosi_1999,Seon_2016}.

\subsection{The Near-infrared and the Mean Dust Column}\label{res:moments}

Let us consider the near-infrared regime, where the dust is nearly transparent and $\kh\tau_V\ll1$ for most of the intrinsic light.
Each sightline then loses only a small fraction $\kh\tau_V$ of its light, which is proportional to its dust column, and the attenuation thus depends only on the mean dust column, regardless of the spread of dust columns.

To describe how the attenuation departs from this limit at higher opacity, we expand the effective optical depth in powers of the opacity $\kh$,
\begin{equation}
  \teff(\kh)=\avg{\tau_V}\,\kh-\tfrac{1}{2}\sigma_\tau^2\kh^2+\ldots,
\end{equation}
where $\sigma_\tau^2$ is the variance of the dust columns.
The first term is the near-infrared limit, and the negative second term describes the flattening of the attenuation curve relative to the extinction curve (Appendix~\ref{res:bounds}).
However, this expansion is valid only where $\kh\tau_V$ is small for most of the light, and in general it cannot be used in the far-UV, where the attenuation depends on the sightlines with the smallest dust columns.

\subsection{Damping of the Bump by the Spread of Columns}\label{res:bump}

The 2175\,\AA\ bump of the extinction curve is an excess opacity above a smooth continuum, and a spread of dust columns damps this bump in the attenuation curve.
On a sightline with a high optical depth, the light at 2175\,\AA\ is already fully attenuated by the continuum opacity, and the excess opacity has no further effect.
On a sightline with a low optical depth, the excess opacity attenuates only a small fraction of the light.

Using the transmission of a gamma distribution (Table~\ref{tab:families}), we find that its normalized attenuation curve is
\begin{equation}
  \frac{A_\lambda}{A_V}=\frac{\ln(1+\theta\khl)}{\ln(1+\theta)},
\end{equation}
which depends only on the clump depth $\theta$ for a given extinction curve.
The bump has its full amplitude for a uniform screen ($\theta\to0$), and it becomes weaker as $\theta$ increases.
If a fraction of the light is unobscured, most of the escaping light is unobscured as the UV attenuation approaches its upper limit (Section~\ref{sec:geom}), and the bump thus disappears.

A spread of dust columns therefore flattens the slope and weakens the bump at the same time, in agreement with the slope--bump relation of \citet{Kriek_2013} (Section~\ref{sec:kc}) and with the weaker bumps of lognormal screens \citep{Fischera_2011} and radiative transfer calculations \citep{Seon_2016,Narayanan_2018a}.

%% file: appendix/C1-families.tex
\section{Closed Forms for the Column Distributions}\label{app:families}

Below we derive the closed forms of the transmission in Table~\ref{tab:families}, and evaluate the lognormal distribution numerically.
For each star--dust geometry, we first obtain the dust column distribution $P(\tau_V)$, the fraction of the starlight that lies behind each dust column, from the positions of the stars and the dust.
We then calculate its Laplace transform (Equation~(\ref{eq:T})), where $\kh$ is the dust opacity at the wavelength of interest relative to the V band.
We consider stars of a single age and omit $t$ from the notation.

\subsection{Screens and Independent Layers}\label{app:fam:screens}\label{app:fam:screen}\label{app:fam:mix}\label{app:fam:layers}

\paragraph{Uniform Screen}

The simplest geometry is the uniform screen, in which all stars lie behind the same dust column $\tau_0$.
The dust column distribution is then the Dirac delta function $\delta(\tau_V-\tau_0)$, which is zero at all columns except $\tau_0$, and we thus have
\begin{equation}
  P(\tau_V)=\delta(\tau_V-\tau_0),\qquad T(\kh)=e^{-\tau_0\kh}.
  \label{eq:fam-screen}
\end{equation}

\paragraph{Covering Fraction and Mixtures}

Let us consider dust that covers only part of the stars.
A fraction $\fu$ of the starlight then reaches the observer without crossing any dust, and the rest is behind a screen of column $\tau_0$ \citep{Lower_2022}.
The dust column distribution is thus the sum of two delta functions,
\begin{equation}
  P(\tau_V)=\fu\,\delta(\tau_V)+(1-\fu)\,\delta(\tau_V-\tau_0).
  \label{eq:fam-cover-p}
\end{equation}
The transmission is then
\begin{equation}
  T(\kh)=\fu+(1-\fu)\,e^{-\tau_0\kh}.
  \label{eq:fam-cover}
\end{equation}
Partial covering is thus a special case of the mixture in Equation~(\ref{eq:combine}).
An unobscured fraction can be added in the same way to any other geometry in the table.
For the gamma distribution with an unobscured fraction, $\avg{\tau_V}$ in the table is the mean dust column of the obscured stars only.

\paragraph{Independent Layers}

Let us consider a star that lies behind two layers of dust with statistically independent columns.
The distribution of the total column $\tau_V$ is the convolution of the distributions of the two columns,
\begin{equation}
  P(\tau_V)=\int_0^{\tau_V}P_1(\tau)\,P_2(\tau_V-\tau)\,\dd\tau.
  \label{eq:fam-layers-p}
\end{equation}
The Laplace transform of a convolution is the product of the Laplace transforms, and the transmissions of the two layers thus multiply,
\begin{equation}
  T(\kh)=T_1(\kh)\,T_2(\kh).
  \label{eq:fam-layers}
\end{equation}
This product is exact when light is scattered only in the forward direction (\citealt{Charlot_2000}, their Equations 6 and 7).

\subsection{Stars Mixed with Dust}\label{app:fam:mixed}\label{app:fam:slab}\label{app:fam:sphere}\label{app:fam:beta}

\paragraph{Stars Mixed through a Slab}

Let us consider a face-on plane-parallel slab with uniform stellar emissivity and dust density, where $\tau_0$ is the dust column through the whole slab.
The stars near the side toward the observer are almost unobscured, while the stars at the far side lie behind all of the dust.
The dust column toward a star is $\tau_V=\varsigma\tau_0$, where $\varsigma\in[0,1]$ is the depth of the star as a fraction of the slab thickness, measured from the side toward the observer.
Since the stars are spread uniformly in depth, all columns between zero and $\tau_0$ are equally common,
\begin{equation}
  P(\tau_V)=\frac{1}{\tau_0},\qquad 0\le\tau_V\le\tau_0.
  \label{eq:fam-slab-p}
\end{equation}
The transmission is then
\begin{equation}
  T(\kh)=\frac{1}{\tau_0}\int_0^{\tau_0}e^{-\kh\tau_V}\,\dd\tau_V
  =\frac{1-e^{-\tau_0\kh}}{\tau_0\kh}.
  \label{eq:fam-slab}
\end{equation}
When the slab is optically thick, the exponential in the numerator is negligible and the transmission is $1/(\tau_0\kh)$.
This means that the observed light comes mostly from the stars within about one optical depth of the near side.

\paragraph{Stars Mixed through a Sphere}

We next consider a uniform sphere of stars and dust with radius $r_0$, viewed by an observer at infinity along $+z$.
We define the radial column of the sphere, $\tau_0=\kappa_V\rho_{\rm d}r_0$, as the optical depth from the center to the surface.
The light of a star at cylindrical radius $b$ and height $z$ crosses only the dust between the star and the surface at $z=+\sqrt{r_0^2-b^2}$.
The dust column toward the star is thus $\tau_V=\kappa_V\rho_{\rm d}\,(\sqrt{r_0^2-b^2}-z)$.
In units of $r_0$, with $u=b/r_0$ and $\zeta=z/r_0$, this column is
\begin{equation}
  \tau_V=\tau_0\left(\sqrt{1-u^2}-\zeta\right),
  \label{eq:fam-sphere-column}
\end{equation}
which ranges from 0 at the near surface to $2\tau_0\sqrt{1-u^2}$ at the far surface.

The fraction of the light from a ring at distance $u$ from the axis and height $\zeta$ is the volume of the ring, $2\pi r_0^3\,u\,\dd u\,\dd\zeta$, divided by the volume of the sphere, $4\pi r_0^3/3$.
Changing the height to the column with Equation~(\ref{eq:fam-sphere-column}) at fixed $u$, we obtain
\begin{equation}
  \dd P=\frac{3}{2}\,u\,\dd u\,\dd\zeta=\frac{3}{2\tau_0}\,u\,\dd u\,\dd\tau_V.
  \label{eq:fam-sphere-jac}
\end{equation}
A column $\tau_V$ is possible only for $u\le u_{\max}=\sqrt{1-(\tau_V/2\tau_0)^2}$.
Integrating Equation~(\ref{eq:fam-sphere-jac}) from $u=0$ to $u_{\max}$, we obtain the density in Table~\ref{tab:families},
\begin{equation}
  P(\tau_V)=\frac{3}{4\tau_0}\left[1-\left(\frac{\tau_V}{2\tau_0}\right)^2\right],
  \qquad 0\le\tau_V\le 2\tau_0.
  \label{eq:fam-sphere-pdf}
\end{equation}

The transmission is the Laplace transform of Equation~(\ref{eq:fam-sphere-pdf}), and is also the mean probability that a photon escapes from a uniform sphere \citep{Osterbrock_1989,Varosi_1999}.
With $q=\tau_0\kh$, the radial optical depth at the wavelength of interest, we obtain
\begin{equation}
  T(\kh)=\frac{3\left[2q^2-1+(2q+1)e^{-2q}\right]}{8q^3}.
  \label{eq:fam-sphere}
\end{equation}

\paragraph{A Beta Distribution on a Finite Interval}

In the mixed slab, all dust columns up to a maximum are equally common.
The beta distribution is a more general case, in which the columns still lie between zero and a maximum $\tau_{\rm max}$, but the stars can be concentrated toward low or high columns.
With shape parameters $a>0$ and $b>0$, the dust column distribution is
\begin{equation}
\begin{split}
  P(\tau_V)={}&\frac{1}{{\rm B}(a,b)\,\tau_{\rm max}}
  \left(\frac{\tau_V}{\tau_{\rm max}}\right)^{a-1}\\
  &\times\left(1-\frac{\tau_V}{\tau_{\rm max}}\right)^{b-1},
\end{split}
  \label{eq:fam-beta-pdf}
\end{equation}
for $0<\tau_V<\tau_{\rm max}$, where ${\rm B}(a,b)=\Gamma(a)\Gamma(b)/\Gamma(a+b)$ is the beta function.
We write the column as a fraction of the maximum, $u=\tau_V/\tau_{\rm max}$, and define $q=\tau_{\rm max}\kh$.
Equation~(\ref{eq:T}) then becomes Kummer's integral,
\begin{equation}
  \begin{aligned}
  T(\kh)&=\frac{1}{{\rm B}(a,b)}\int_0^1 e^{-qu}\,u^{a-1}(1-u)^{b-1}\,\dd u\\
  &=M(a;a+b;-q),
  \end{aligned}
  \label{eq:fam-beta}
\end{equation}
where $M(a;c;z)={}_1F_1(a;c;z)$ is Kummer's confluent hypergeometric function.
The case $a=b=1$ is the mixed slab of Equation~(\ref{eq:fam-slab}).

\subsection{Clumps}\label{app:fam:clumps}\label{app:fam:poisson}\label{app:fam:gamma}\label{app:fam:mega}\label{app:general}

\paragraph{Poisson Clumps}

When the dust is in clumps, some sightlines cross several clumps while others cross none, and the dust column thus varies from star to star.
We place identical clumps of V-band depth $\tau_c$ at random in a layer in front of the stars, with a mean number $N$ of clumps along a sightline \citep{Natta_1984}.
A sightline either crosses a whole clump or misses it, and thus the column of one star is $n\tau_c$ for an integer $n$.
Since the clumps are placed independently, the number $n$ follows a Poisson distribution, and the dust column distribution is a sum of delta functions,
\begin{equation}
  P(\tau_V)=\sum_{n=0}^{\infty}e^{-N}\frac{N^n}{n!}\,\delta(\tau_V-n\tau_c).
  \label{eq:fam-poisson-p}
\end{equation}
The Laplace transform of each delta function is $e^{-n\tau_c\kh}$, and with the Poisson series $\sum_n(N e^{-\tau_c\kh})^n/n!=\exp(N e^{-\tau_c\kh})$, we obtain the closed form,
\begin{equation}
\begin{aligned}
  T(\kh)
  &=\sum_{n=0}^{\infty}e^{-N}\frac{N^n}{n!}\,e^{-n\tau_c\kh} \\
  &=\exp[-N(1-e^{-\tau_c\kh})].
\end{aligned}
  \label{eq:fam-poisson}
\end{equation}
Here $1-e^{-\tau_c\kh}$ is the fraction of the light that is lost in one clump, and the effective optical depth is this fraction multiplied by the mean number of clumps $N$.

\paragraph{The Gamma Distribution}

For stars behind a clumpy layer, the gamma distribution describes dust columns of any positive value, instead of only multiples of one clump depth.
With the mean column $\avg{\tau_V}$ and the clump depth $\theta$ (Section~\ref{sec:geom}), its scale parameter, the gamma density adopted in Section~\ref{sec:clumpy} is
\begin{equation}
  P(\tau_V)=\frac{\tau_V^{\avg{\tau_V}/\theta-1}\,e^{-\tau_V/\theta}}{\Gamma(\avg{\tau_V}/\theta)\,\theta^{\avg{\tau_V}/\theta}},
  \label{eq:fam-gamma-pdf}
\end{equation}
for $\tau_V>0$ and $\theta>0$, where the shape $\avg{\tau_V}/\theta$ is the mean in units of the scale.
As $b\to\infty$ at $\tau_{\rm max}=b\theta$, the beta density of Equation~(\ref{eq:fam-beta-pdf}) tends to a gamma density of shape $a$ and scale $\theta$.

Substituting the gamma density into Equation~(\ref{eq:T}) with $u=\tau_V(\kh+1/\theta)$, we obtain the same average that \citet{Barker_1996} evaluated for clouds,
\begin{equation}
  T(\kh)=(1+\theta\kh)^{-\avg{\tau_V}/\theta}.
  \label{eq:fam-gamma}
\end{equation}

At fixed mean, $\ln(1+\theta\kh)/\theta\to\kh$ as $\theta\to0$, and the gamma distribution thus becomes a uniform screen, $T(\kh)=e^{-\avg{\tau_V}\kh}$.

\begin{figure*}[t]
\centering\includegraphics[width=\textwidth]{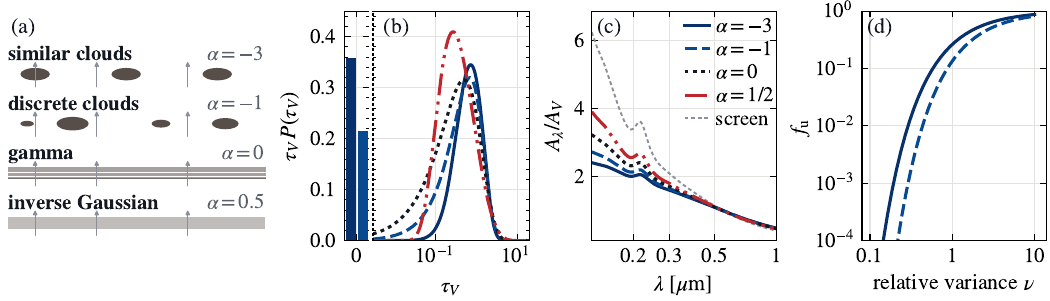}
\caption{Four clumpy media of one family at equal mean column, $\avg{\tau_V}=0.5$, and relative variance of the columns, $\nu={\rm Var}(\tau_V)/\avg{\tau_V}^2=1.3$.
(a) Sightlines for $\alpha=-3$ (clouds of similar depth), $-1$ (discrete clouds), $0$ (gamma), and $1/2$ (inverse Gaussian).
(b) Column distributions $\tau_VP(\tau_V)$; the markers at $\tau_V=0$ show unobscured light.
(c) Normalized attenuation curves at $\eta=1$ (the absorption limit), with a screen (dotted).
(d) Unobscured fraction against $\nu=(1-\alpha)\,\theta/m$, for $\alpha=-3$ and $-1$.
}\label{fig:clumps}
\end{figure*}

\paragraph{Mega-grains}

The mega-grain approximation treats each spherical clump as one large dust grain \citep{Neufeld_1991}, including clumps embedded in thinner dust \citep{Hobson_1993,Varosi_1999}, and has been applied to disk galaxies \citep{Inoue_2005,Nishida_2022}.
Unlike in the Poisson clumps above, a sightline through the center of a spherical clump crosses more dust than a sightline near the edge.
We assume that the clumps are uniform spheres of radius $r_c$ with optical depth $\tau_c$ from center to edge, in an interclump medium of V-band column $\tau_{\rm icm}$ that every sightline crosses.
If a sightline passes through a clump at a perpendicular distance $u\,r_c$ from its center, the optical depth through the clump is $\tau_{\rm los}=2\tau_c\sqrt{1-u^2}$.
The sightlines are spread uniformly over the projected area of the clump, and thus a fraction $2u\,\dd u$ of them pass between $u$ and $u+\dd u$.
The dust column distribution of one clump is then
\begin{equation}
  P_1(\tau_{\rm los})=\frac{\tau_{\rm los}}{2\tau_c^2},
  \qquad 0\le\tau_{\rm los}\le 2\tau_c.
  \label{eq:fam-mega-p}
\end{equation}

The number of clumps along a sightline again follows a Poisson distribution with mean $N$, but the transmission of one clump is now the Laplace transform of $P_1$.
With $q=\tau_c\kh$, the fraction of photons lost in one clump, which is one minus this transform, is
\begin{equation}
  P_{\rm int}(q)
  =1-\frac{1}{2q^2}
  +\left(\frac{1}{q}+\frac{1}{2q^2}\right)e^{-2q}.
  \label{eq:fam-pint}
\end{equation}
We then replace $1-e^{-\tau_c\kh}$ in Equation~(\ref{eq:fam-poisson}) with $P_{\rm int}$, multiply by the transmission of the dust between the clumps, which is a uniform screen, and obtain
\begin{equation}
  T(\kh)=e^{-\tau_{\rm icm}\kh}\,\exp[-N\,P_{\rm int}(\tau_c\kh)].
  \label{eq:fam-mega}
\end{equation}

%% file: appendix/C2-general-family.tex
\paragraph{Clumps with a Spectrum of Depths}

The same mean dust column can consist of a few deep clumps or of many shallow clumps, and the transmission is different in the two cases.
Here we derive the transmission of independent clumps with a spectrum of depths, in which an index $\alpha$ determines which of these cases applies to the obscured light.

Since the clumps are placed independently, the number of clumps with V-band depths between $\tau_c$ and $\tau_c+\dd\tau_c$ that a sightline crosses follows a Poisson distribution with mean $n(\tau_c)\,\dd\tau_c$, independent of the numbers of clumps with other depths.
The clumps in this range of depths multiply the transmission by the Poisson-clump factor of Equation~(\ref{eq:fam-poisson}), $\exp[-n(\tau_c)\,\dd\tau_c\,(1-e^{-\kh\tau_c})]$.
The total transmission is the product of these factors over all depths, and its logarithm is thus an integral,
\begin{equation}
  \ln T(\kh)=-\int_0^\infty n(\tau_c)\left(1-e^{-\kh\tau_c}\right)\dd\tau_c .
  \label{eq:clumpsum}
\end{equation}

To specify the spectrum of clump depths $n(\tau_c)$, let us consider uniform spherical clouds of the same internal density, with radii distributed as $\dd N/\dd r_c\propto r_c^{-\xi}$.
The probability that a sightline crosses a cloud is proportional to the projected area of the cloud, and the cloud column scales with the radius, $\tau_c\propto r_c$.
We thus have $n(\tau_c)\propto\tau_c^{-1-\alpha}$ with $\alpha=\xi-3$, and shallow clumps become relatively more common as $\alpha$ increases.
We add an exponential cutoff at depth $\theta$, which limits the number of very deep clumps, and the spectrum is then $n(\tau_c)=C_n\,\tau_c^{-1-\alpha}e^{-\tau_c/\theta}$, where the normalization $C_n$ is determined below from the mean dust column.

Inserting this spectrum into Equation~(\ref{eq:clumpsum}), we obtain $\ln T$ as $-C_n$ times a difference of two gamma-function integrals,
\begin{equation}
\begin{split}
  \int_0^\infty\tau_c^{-1-\alpha}&\left[e^{-\tau_c/\theta}-e^{-\tau_c(\kh+1/\theta)}\right]\dd\tau_c \\
  &=\Gamma(-\alpha)\,\theta^{-\alpha}\left[1-(1+\theta\kh)^\alpha\right],
\end{split}
  \label{eq:fam-spectrum-int}
\end{equation}
where, for $0\le\alpha<1$, each term diverges at small $\tau_c$ but their difference converges, and the right-hand side is valid by analytic continuation in $\alpha$.
The mean column is the first derivative of $-\ln T$ at $\kh=0$,
\begin{equation}
  m=\int_0^\infty\tau_c\,n(\tau_c)\,\dd\tau_c=C_n\,\Gamma(1-\alpha)\,\theta^{1-\alpha},
\end{equation}
which is finite only for $\alpha<1$.
We eliminate $C_n$ using this mean and the identity $\Gamma(1-\alpha)=-\alpha\,\Gamma(-\alpha)$, and obtain the transmission for every $\alpha<1$,
\begin{equation}
  \ln T(\kh)=-\frac{m}{\theta}\,\frac{(1+\theta\kh)^\alpha-1}{\alpha},
  \label{eq:clumpy}
\end{equation}
where $m=\avg{\tau_V}$ is the mean column.

The variance of the column is the second derivative of $\ln T$ at $\kh=0$, ${\rm Var}(\tau_V)=(1-\alpha)\,m\theta$.
Equation~(\ref{eq:clumpy}) is the logarithm of the Laplace transform of the three-parameter family of \citet{Hougaard_1986}.
For $\alpha<0$, this family is the compound Poisson distribution with gamma-distributed clump depths \citep{Aalen_1992}, the distribution of the total depth of a Poisson number of clumps.

Figure~\ref{fig:clumps} shows four members of the family with the same mean column and relative variance of the columns, from clouds of similar depth ($\alpha=-3$) to the inverse Gaussian ($\alpha=1/2$).
As $\alpha$ becomes more negative, the same mean and variance come from fewer and deeper clumps along the sightlines (panel a).
More of the light then crosses no clump (the markers at zero column in panel b), and the attenuation curve is flatter (panel c).
Panel (d) shows that, for $\alpha<0$, the unobscured fraction rises with the relative variance.

For $\alpha<0$, a sightline crosses a finite number of clumps, on average $m/(\theta|\alpha|)$, and the clump depths follow a gamma distribution with shape $|\alpha|$, scale $\theta$, and mean $|\alpha|\theta$.
The unobscured fraction is the probability that a sightline crosses no clump, and follows from the limit of Equation~(\ref{eq:clumpy}) at large $\kh$, where $(1+\theta\kh)^\alpha$ tends to zero,
\begin{equation}
  \fu=\exp\left(-\frac{m}{\theta|\alpha|}\right).
  \label{eq:fuclumpy}
\end{equation}
The unobscured fraction is thus determined by the dust column distribution and is not a free parameter.
For $0\le\alpha<1$, which includes the gamma distribution at $\alpha=0$ and the inverse Gaussian at $\alpha=1/2$, the number of shallow clumps diverges, and every sightline thus crosses some dust, with $\fu=0$.

The index $\alpha$ is not constrained by the data, since the $\chi^2$ of the calibration of the fiducial model (Appendix~\ref{app:fitsetup}) differs by at most 2.3 from its value at $\alpha=0$ for $\alpha$ between $-0.6$ and 0.3.
In the model of Section~\ref{sec:params}, we adopt $\alpha=0$, the limit in which Equation~(\ref{eq:clumpy}) becomes the transmission of the gamma distribution (Equation~(\ref{eq:fam-gamma})).

\subsection{The Lognormal Distribution}\label{app:fam:lognormal}

The columns through a turbulent screen follow a lognormal distribution \citep{Fischera_2003,Fischera_2005,Fischera_2011}, which means that the logarithm of the dust column has a normal distribution.
If $\ln\tau_V$ has mean $\mu$ and variance $\sigma^2$, the dust column distribution is
\begin{equation}
  P(\tau_V)=\frac{1}{\tau_V\sigma\sqrt{2\pi}}
  \exp\!\left[-\frac{(\ln\tau_V-\mu)^2}{2\sigma^2}\right].
  \label{eq:fam-lognormal-pdf}
\end{equation}
The integrand of Equation~(\ref{eq:T}) has no analytic antiderivative, but the substitution $y=(\ln\tau_V-\mu)/(\sqrt{2}\,\sigma)$ converts the transmission to an average over a Gaussian weight, the Gauss--Hermite form,
\begin{equation}
  T(\kh)=\pi^{-1/2}\int_{-\infty}^{\infty}e^{-y^2}
  \exp(-\kh\,e^{\mu+\sqrt{2}\,\sigma y})\,\dd y,
  \label{eq:fam-lognormal}
\end{equation}
which we evaluate numerically with a Gauss--Hermite rule, a weighted sum of the integrand at a set of points.

The gamma distribution adopted in the fiducial model (Section~\ref{sec:params}) approximates the lognormal.
Gamma distributions fitted to the attenuation of lognormal column distributions with $\sigma=0.5$--2 and mean columns of 0.3--3 reproduce $A_\lambda/A_V$ to an rms of at most 0.018 and $A_V$ to within 0.7\%.

%% file: appendix/D1-wd01.tex
\subsection{The WD01 Dust Grain Model}\label{app:wd01}

The abundance $\fC$ of the small carbonaceous dust grains is a free parameter of the Laplace dust model (Section~\ref{sec:grains}), and their absorption and scattering must be scaled together with it.
Since the published WD01 tables provide only the whole mixture, we calculate the cross sections from the WD01 size distributions.

In the WD01 model, the carbonaceous and silicate dust grains both follow a power-law size distribution with an exponential cutoff.
The 2175\,\AA\ bump is produced by two additional log-normal populations of small carbonaceous dust grains, centered at radii of 3.5 and 30\,\AA.
The abundance $\fC=b_{\rm C}/(6.0\times10^{-5})$, where $b_{\rm C}$ is the carbon abundance of the two log-normal populations, scales both populations and leaves the power-law dust grains unchanged.
Thus, $\fC=1$ is the MW mixture at $R_V=3.1$, and $\fC=0$ is the same mixture without the log-normal populations.
For the SMC bar dust grains of Appendix~\ref{app:atlas}, we use the WD01 size distribution for the SMC bar, which has no log-normal populations.

The cross sections of the silicate and graphite dust grains are calculated using Mie theory from the \citet{Draine_2003a} dielectric functions.
As in \citet{Li_2001}, the carbonaceous dust grains are a mixture of PAHs, which dominate at the smallest radii and do not scatter light, and graphite.
The asymmetry parameter $g_\lambda$ of the mixture, which is used in the Monte Carlo calculation of Appendix~\ref{app:mc}, is the mean weighted by the scattering cross section.

\begin{figure}[t]
\centering\includegraphics[width=\columnwidth]{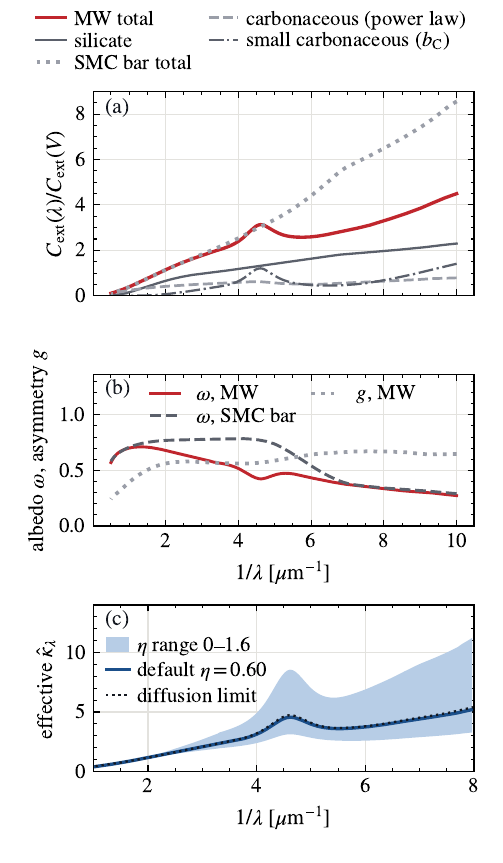}
\caption{Extinction, albedo, and effective extinction curve of the \citet{Weingartner_2001} dust grain model.
(a) Extinction by component, normalized to the MW total at V, with the SMC-bar total dotted.
(b) Albedo $\omega$ of the MW and SMC-bar dust grains and the MW asymmetry parameter $g$.
(c) Effective extinction curve (Equation~(\ref{eq:eta})) of the MW dust grains at the default $\eta$ (solid line), with the range of $\eta$ from 0 to 1.6 shaded and the diffusion limit dotted.
}\label{fig:grains}
\end{figure}

The calculated MW mixture agrees with the published table to an rms of 0.05 in $\kappa_\lambda/\kappa_V$ over 1250--10000\,\AA.
From $\fC=1$ to $\fC=0$, the extinction at 2175\,\AA, normalized at V, falls from 3.12 to 2.01, as the contribution of the log-normal populations is removed (Figure~\ref{fig:grains}a).
The opacity at V that relates the mean dust column $m_0$ to a dust surface density in Equation~(\ref{eq:sigmadust}) is $\kappa_V=2.7\times10^4$\,cm$^2$\,g$^{-1}$ for the MW mixture, and the albedo at V is $\omega_V=0.69$.

%% file: appendix/D2-varying-curves.tex
\subsection{Spatially Varying and Age-Dependent Extinction Curves}\label{app:vary}

In the main text, we assume the same dust grain mixture for all sightlines of a galaxy (Section~\ref{sec:rt}).
However, the mixture can vary between the dust in front of young and old stars, and from one sightline to the next.
Let us first assume that all the dust in front of stars of the same age has the same extinction curve.
Each age then has its own effective extinction curve $\kh_\lambda(t)$ in Equation~(\ref{eq:agemodel}), and nothing else changes.
Models of evolving dust grain size distributions can provide such time-dependent extinction curves \citep{Aoyama_2020,Matsumoto_2024}.

In general, a sightline crosses a mixture of $J$ dust grain populations and is described by the amount of dust of each population.
For population $j$, this amount is the V-band optical depth $\tau_j\ge0$, and the wavelength dependence is the normalized extinction curve $\kh_{j\lambda}=\kappa_{j\lambda}/\kappa_{jV}$, or the effective extinction curve (Equation~(\ref{eq:eta})) when scattering is included.
The optical depth at wavelength $\lambda$ is the sum over the populations, $\bm{\kh}_\lambda\cdot\bm\tau$, where bold symbols are vectors over the populations.
Since all the extinction curves are normalized at V, the optical depth at V is the total column $\tau_V=\sum_j\tau_j$ for any mixture.
The fraction of this column due to population $j$ is the mixing fraction $f_j=\tau_j/\tau_V$.

Let $P(\bm\tau\,|\,t)$ be the light-weighted joint distribution of the $J$ columns toward stars of age $t$.
As in Equation~(\ref{eq:T}), the transmission is the average of $e^{-\bm{\kh}_\lambda\cdot\bm\tau}$ over these sightlines, which is now a $J$-dimensional Laplace transform,
\begin{equation}
\begin{split}
T_\lambda(t)&=\int P(\bm\tau\,|\,t)\,e^{-\bm{\kh}_\lambda\cdot\bm\tau}\,\dd^J\tau\\
&=\Lap_J\{P(\cdot\,|\,t)\}(\bm{\kh}_\lambda),
\end{split}
\label{eq:multiT}
\end{equation}
evaluated at the opacities of the $J$ populations at that wavelength.

Let us now consider sightlines with the same total column but different mixing fractions.
At a wavelength where the populations differ in opacity, these sightlines have different optical depths, and more light escapes through the sightlines with lower optical depths.
The variation of the mixture thus acts as an additional spread of dust columns (Appendix~\ref{res:moments}) that depends on wavelength.

To calculate this effect, we separate the total column from the mixing fractions. Write $P(\bm\tau\,|\,t)\,\dd^J\tau=P(\tau_V\,|\,t)\,P(\bm f\,|\,\tau_V,t)\,\dd\tau_V\,\dd^{J-1}f$.
We assume that the moments of the mixing fractions do not depend on the total column, i.e., the mixture of a sightline is unrelated to how much dust it crosses.
At fixed column, the logarithm of the transform of the mixing fractions, expanded to second order, is
\begin{equation}
\begin{split}
  \ln\Lap_J\{P(\bm f\,|\,\tau_V,t)\}(\tau_V\bm{\kh}_\lambda)\simeq{}&-\tau_V\,\bm{\kh}_\lambda\cdot\avg{\bm f}\\
  &+\tfrac12\tau_V^2\,\bm{\kh}_\lambda^{\!\top}\bm\Sigma_f\bm{\kh}_\lambda,
\end{split}
\end{equation}
where $\avg{\bm f}$ is the mean and $\bm\Sigma_f$ the covariance matrix of the mixing fractions.
The first term is the attenuation by the mean extinction curve, $\bar\kh_\lambda=\bm{\kh}_\lambda\cdot\avg{\bm f}$.
In the second term, $\bm{\kh}_\lambda^{\!\top}\bm\Sigma_f\bm{\kh}_\lambda$ is the variance of the extinction curve $\bm{\kh}_\lambda\cdot\bm f$ between sightlines.

Averaged over $P(\tau_V\,|\,t)$, the variance adds $\tfrac12\avg{\tau_V^2}\,\bm{\kh}_\lambda^{\!\top}\bm\Sigma_f\bm{\kh}_\lambda$ to the second-order term of $\ln T_\lambda=-\teff$ (Appendix~\ref{res:moments}).
For a gamma distribution, the spread of the total columns alone contributes $\tfrac12\theta\avg{\tau_V}\bar\kh_\lambda^2$.
To this order, the variation of the mixing fractions is thus equivalent to an extra clump depth
\begin{equation}
  \Delta\theta(\lambda)=\frac{\avg{\tau_V^2}\,\bm{\kh}_\lambda^{\!\top}\bm\Sigma_f\bm{\kh}_\lambda}{\avg{\tau_V}\,\bar\kh_\lambda^2}.
\end{equation}
The extra clump depth is never negative, because it is proportional to a variance.
It vanishes at V, as the mixing fractions sum to one ($\bm\Sigma_f\bm{\kh}_V=0$), and wherever the extinction curves of the populations coincide, and is largest where they differ most.
Where the populations differ in the UV, the variation of the mixture thus lowers the UV attenuation but not $A_V$, which flattens the attenuation curve.

To first order, the attenuation depends on the dust grains only through the mean extinction curve at each age, which we describe with the parameters $\fC$ and $\eta$.
This expansion holds where $\kh\tau_V$ is small for most of the light, as in Appendix~\ref{res:moments}.

%% file: appendix/E1-mc-scattering.tex
\subsection{Monte Carlo Scattering Calculation}\label{app:mc}

\begin{figure}[t]
\centering\includegraphics[width=\columnwidth]{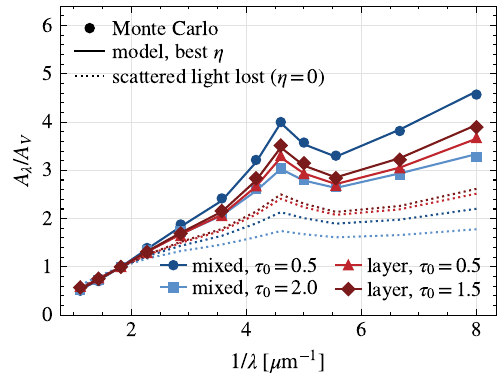}
\caption{Scattering treated as an effective absorption, compared with Monte Carlo radiative transfer through plane-parallel slabs.
The attenuation curves are normalized at V and averaged over viewing angles, for stars mixed with dust (blue) and for a dust layer above the stars (red), where $\tau_0$ is the vertical V-band extinction optical depth.
Points show the Monte Carlo attenuation curves, and lines the closed-form model of the same slab with the best scattering index (solid) and with all the scattered light lost, $\eta=0$ (dotted).
}\label{fig:scatter}
\end{figure}

Here we test how well one scattering index $\eta$ describes the scattered light (Section~\ref{sec:eff}), using Monte Carlo calculations of plane-parallel slabs.
We consider slabs of stars mixed uniformly with dust, with vertical V-band extinction optical depths of $\tau_0=0.5$ and 2, and layers of dust above the stars, with $\tau_0=0.5$ and 1.5.
The calculations use the Henyey--Greenstein phase function \citep{Baes_2022a} and the WD01 MW dust grains with $\fC=1$ (Appendix~\ref{app:wd01}).
We then fit $\eta$ to the normalized Monte Carlo attenuation curve, using the closed-form transmission of the same geometry (the mixed slab and the uniform screen of Table~\ref{tab:families}).
We find that one index per slab reproduces the Monte Carlo attenuation curves, averaged over viewing angles, to an rms of 0.026--0.035 in $A_\lambda/A_V$, compared with 0.59--1.27 when all the scattered light is assumed to be lost ($\eta=0$; Figure~\ref{fig:scatter}).

\begin{figure*}[t]
\centering\includegraphics[width=\textwidth]{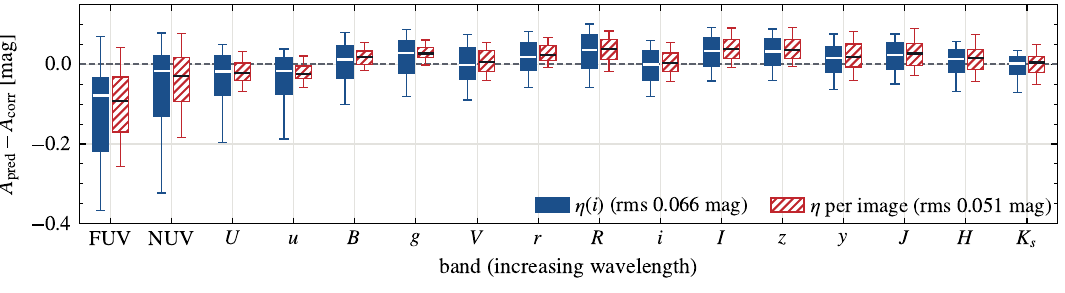}
\caption{Residuals $A_{\rm pred}-A_{\rm corr}$ in each band, for the 186 dusty TNG50-\textsc{SKIRT} images, where $A_{\rm pred}$ is the attenuation calculated from the particle dust columns and $A_{\rm corr}$ is that of the radiative transfer, corrected to the full bands (Appendix~\ref{app:atlas}).
In each band, the left box shows the residuals for the inclination-dependent index, $0.49+0.35\cos i$, and the right box (hatched) those for the index fitted to each image.
The boxes span the 16--84\% range about the median, and the whiskers the 2.5--97.5\% range.
The legend shows the rms over the 16 bands of each case (Table~\ref{tab:atlas_rms}).}\label{fig:atlas_resid}
\end{figure*}

The best index depends on the star--dust geometry and the viewing angle.
It is 1.22 and 1.06 for the two mixed slabs, and 0.64 and 0.71 for the two layers, in which the backscattered light is lost.
The best index also increases from edge-on to face-on, as for the TNG50 images (Section~\ref{sec:atlasresults}).
For six of the twelve combinations of slab and viewing angle, four with $A_V$ below 0.14\,mag and the two dust layers seen nearly edge-on, no index reproduces the Monte Carlo attenuation curve.
For the mixed slabs, the absorbed luminosity of Equation~(\ref{eq:labs}) is higher than the Monte Carlo value by at most 5\% for a constant SFR over the last 100\,Myr, a constant SFR over 10\,Gyr, and a delayed-$\tau$ SFH with $\tau=3$\,Gyr, and by at most 14\% for a delayed-$\tau$ SFH with $\tau=1$\,Gyr.

%% file: appendix/E2-tng50-skirt.tex
\subsection{The TNG50-SKIRT Comparison}\label{app:atlas}\label{app:atlas:sample}\label{app:atlas:eta}\label{app:etaband}\label{app:columnstats}

Here we describe the sample and the fits of the TNG50-\textsc{SKIRT} comparison (Section~\ref{sec:atlas}), in which a scattering index that depends only on the inclination reproduces the attenuation to an rms of 0.066\,mag.
From the TNG50-\textsc{SKIRT} Atlas \citep{Baes_2024}, we select 54 central galaxies with stellar masses of $10^{9.8}$--$10^{11.5}\,{\rm M}_\odot$ that span stellar mass, sSFR, and rotational support, and use the 186 images of 43 galaxies with $A_V\ge0.10$.
The inclination $i$ of each image is the angle between the line of sight and the stellar angular momentum within twice the half-mass radius.
The dust column toward every star particle is calculated on a 117\,pc grid from the TNG50-1 particles \citep{Nelson_2019a}, using the dust model of the atlas \citep{Trcka_2022,Baes_2024}.

For each image, we correct the dust-free fluxes from the pivot wavelength of each band to the full band using the \citet{Bruzual_2003} spectra, and find the index that minimizes the rms over the 16 bands at fixed V-band extinction columns.
We then fit $\eta(i)=\eta_0+\eta_1\cos i$ to the 186 indices, and find $\eta_0=0.49$ (16--84\% range 0.46--0.52) and $\eta_1=0.35$ (0.28--0.42).
Separate relations for the thirds of the galaxies in sSFR do not predict the indices of galaxies left out of the fit significantly better.
With $\eta(i)$ refitted for other dust grains, the rms of 0.066\,mag becomes 0.067\,mag for the WD01 Milky Way dust grains, 0.065\,mag for the Astrodust dust grain model \citep{Hensley_2023}, and 0.161\,mag for the WD01 SMC bar dust grains.

For SED inference with unknown inclination, we recommend a flat prior over $\eta$ of 0--1.6, which includes the range of 90\% of the TNG50 images, widened by the shifts between dust grain models, and the limit in which all the scattered light is lost ($\eta=0$).
The relation of Section~\ref{sec:etai} for the WD01 Milky Way dust grains, $\eta(i)=0.34+0.78\cos i$, has a scatter of 0.20.
For a uniform distribution of $\cos i$ and the measured scatter of the images about the relation, 90\% of the indices lie between 0.23 and 1.26.
The mean index is higher by 0.34 for the THEMIS dust grain model and lower by 0.16 for the Astrodust model than for the WD01 dust grains.

To describe the dust columns, we fit a gamma distribution to the Laplace transform of the particle columns in four stellar-age groups.
Over the 186 images, the medians and 16--84\% ranges are 0.05 ($-0.02$ to 0.13) for $\beta_{\rm age}$ and 1.10 (0.70--1.87) for $\theta_0/m_0$.

%% file: appendix/F1-fit-setup.tex
Here we describe the data and the likelihood of the calibration of the fiducial model in Section~\ref{sec:calibration}, the fitted values, and the default values and ranges.

\subsection{Data and Model Galaxies}\label{app:fitsetup:data}

We use GSWLC galaxies with good SED fits, both \textit{GALEX} bands, and mid-infrared data. From KC13, we use the 22 of their 32 stacks with $A_V>0.5$.
The sample cuts and the model settings are listed in Table~\ref{tab:fitsetup}.
For the model population at $z\sim0$, we use the SFHs of one subvolume of UniverseMachine \citep{Behroozi_2019a}, whereas Figure~\ref{fig:params} uses a stochastic SFH, from the damped random walk of \citet{Caplar_2019} about a delayed-$\tau$ main sequence \citep{Iyer_2020}.
In the $z\sim0$ population, $m_0$ varies between galaxies over the $A_V$ bins, and $\log m_{\rm bc}$ scatters by $\sigma_{\rm bc}$ about the population mean, while $\theta_0/m_0$, $\beta_{\rm age}$, $\theta_{\rm bc}$, and $\fC$ have one value for all galaxies.
For the KC13 stacks, we calculate the model for a delayed-$\tau$ SFH at a series of ages and interpolate its slope and bump to the $W_{{\rm H}\alpha}$ of each stack.

\input{tables/fitsetup.tex}

We calculate the H$\alpha$ luminosity for case B from the ionizing photons of the FSPS SSPs, reduced by the fraction $f_{\rm lost}$ of Table~\ref{tab:params} \citep{Salim_2018}.
The nebular lines are attenuated by the transmission toward the stars below 10\,Myr, separately for each age.
Following \citet{Reddy_2020}, we calculate the nebular reddening $E_{\rm neb}$ from H$\beta$ and H$\alpha$ and the stellar reddening $E_\star$ from a fit of their stellar attenuation curve, and take the slope $s_{\rm neb}$ of $E_{\rm neb}$ against $E_\star$ through the origin.

\subsection{Likelihood and Errors}\label{app:fitsetup:like}

We convert $A_V$ and $S$ of the model galaxies to the values that the SED fits of the catalog would infer, using a polynomial fitted to mock SED fits.
We then add Gaussian errors equal to the median catalog errors at the $A_V$ of each galaxy, and weight the model galaxies to the catalog $A_V$ distribution.
For model galaxies that all have one intrinsic $S$, these steps alone produce a slope of the medians of only about $-0.02$ in the $A_V$ bins, or 5\% of the observed $-0.50$. The $A_{\rm FUV}$ bins constrain the intrinsic relation only weakly.

For the KC13 stacks, we use half the length of the plotted error bars as the $1\sigma$ error, and for the nebular-to-stellar reddening the published error of \citet{Reddy_2020}.
For the GSWLC medians, we add 0.02\,dex in quadrature to the bootstrap error.
We treat all the points as independent, which neglects the covariance between the medians in bins of $A_V$ and of $A_{\rm FUV}$ and between $\delta$ and $E_b$ of a stack.
With these adopted errors, $\chi^2$ at the default values is 157.4 for 59 points, of which 123.5 is from the 22 KC13 slopes.

The log-likelihood is $-\chi^2/2$ within the prior ranges of Table~\ref{tab:fitvalues}.
The priors marked (log) in the table are flat in the logarithm of the parameter, and the others are flat, apart from the Gaussian prior on $\beta_{\rm age}$.
We exclude models that fail the $z\sim1$ $A_V$ cut of Table~\ref{tab:fitsetup}, and sample the posterior using importance sampling.

\begin{figure*}[tp]
\begin{minipage}[b]{5.0in}
\includegraphics[width=5.0in]{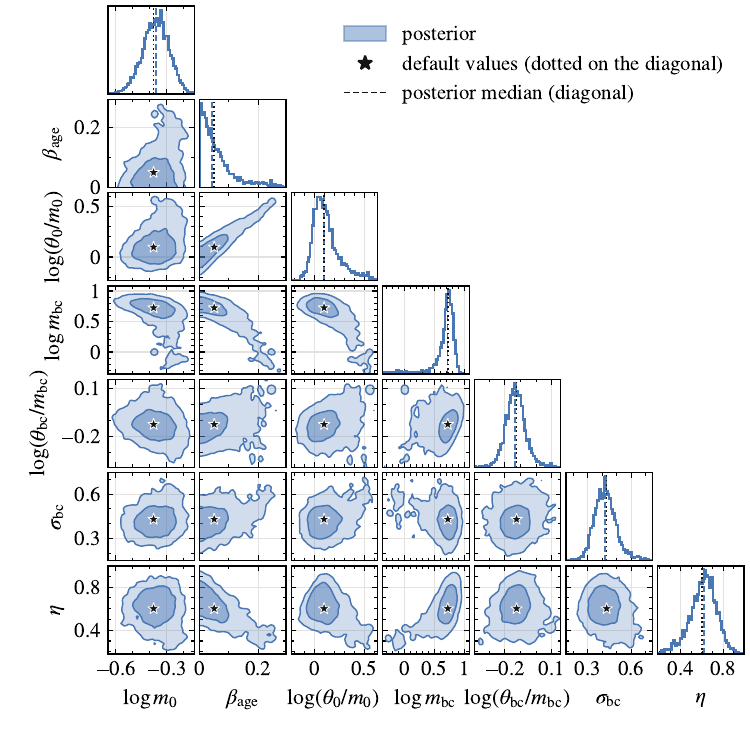}
\end{minipage}\hfill
\begin{minipage}[b]{1.95in}
\caption{Posterior of the seven free parameters of the calibration of the fiducial model (Table~\ref{tab:fitvalues}), from the $z\sim0$ data (GSWLC) and the $z\sim1$ stacks (KC13), with 68\% and 95\% contours.
Stars and dotted lines show the default values of Table~\ref{tab:params}, and dashed lines the posterior medians.
About 4\% of the draws, mostly at low $\theta_{\rm bc}/m_{\rm bc}$, lie outside the axes.}\label{fig:calibration_posterior}
\vspace*{4ex}
\end{minipage}
\end{figure*}

\subsection{Fitted Values}\label{app:fitsetup:values}

Table~\ref{tab:fitvalues} shows the priors and the fitted values, and Figure~\ref{fig:calibration_posterior} the posterior, in which $\beta_{\rm age}$ and $\theta_0/m_0$ are strongly correlated.
The posterior ranges are statistical only and use the adopted errors. The scatter of the KC13 slopes about the model is 2.4 times their published errors, and the ranges of the parameters that these slopes constrain are therefore underestimated.
The constraint on the birth-cloud column $m_{\rm bc}$ comes from the prior over $\beta_{\rm age}$, since the data add little information on $\beta_{\rm age}$ itself.
With a flat prior over $\beta_{\rm age}$, the median of $m_{\rm bc}$ is 2.7, with a 16--84\% range of 0.56--5.8.

To test whether the two epochs require separate geometries, we compare the minimum $\chi^2$, without the priors, of the calibration on both epochs together (seven free parameters) with the sum of the minima of two separate fits (12 in total).
The difference is $\Delta\chi^2=7.34$ ($p=0.20$), and we thus find no evidence for separate geometries. The $p$ value is approximate, since some parameters of the separate fits lie at the edges of their ranges.
When $s_{\rm old}$ is fixed and the other parameters are refitted, the minimum of $\chi^2$ is at $s_{\rm old}=0.2$, and $\chi^2$ is higher by only 0.1 at the default value of 0.05 and 1.3 at the TNG50 median of 1.48.

{\setlength{\tabcolsep}{2.5pt}\renewcommand{\arraystretch}{1.15}
\begin{deluxetable}{lcc}
\tablewidth{\columnwidth}
\tabletypesize{\footnotesize}
\tablecaption{Priors and Posterior Medians of the Calibration of the Fiducial Model, with 16--84\% Ranges\label{tab:fitvalues}}
\tablehead{\colhead{Parameter} & \colhead{Prior} & \colhead{Posterior}}
\startdata
$m_0$ & 0.01--10 (log) & $0.43^{+0.08}_{-0.07}$ \\
$\beta_{\rm age}$ & 0--0.3, Gaussian $0.05\pm0.075$ & $0.04^{+0.07}_{-0.03}$ \\
$\theta_0/m_0$ & 0.25--7.9 (log) & $1.24^{+0.50}_{-0.23}$ \\
$m_{\rm bc}$ & 0.003--32 (log) & $5.2^{+1.1}_{-1.5}$ \\
$\theta_{\rm bc}/m_{\rm bc}$ & $\theta_{\rm bc}$: 0.01--100 (log) & $0.73^{+0.11}_{-0.10}$ \\
$\sigma_{\rm bc}$ & 0--0.8 & $0.42^{+0.08}_{-0.07}$ \\
$\eta$ & 0--1 & $0.62^{+0.11}_{-0.13}$ \\
$\fC$ & fixed & 0.5 \\
$s_{\rm old}$ & fixed & 0.05 \\
\enddata
\end{deluxetable}
}

\subsection{Default Values and Recommended Ranges}\label{app:fitsetup:defaults}

\citet{Salim_2018} measured bump amplitudes for star-forming galaxies in three bins of stellar mass and for quiescent galaxies, from SED fits that assume a fixed young-to-old V-band attenuation ratio.
We measure those of the model galaxies from mock SED fits in which the SFH is known and only the dust parameters vary.
At the default values of Table~\ref{tab:params}, the model has stronger bumps than those measured by \citet{Salim_2018}, by a factor of 1.2 for the lowest stellar mass bin and 3.2 for the highest.

The recommended range of $\theta_0/m_0$ in Table~\ref{tab:params} includes the 16--84\% range of the TNG50 images (Appendix~\ref{app:columnstats}).
The lower limit of $m_{\rm bc}$ is 0.4, to include most of the thin birth clouds allowed with a flat prior over $\beta_{\rm age}$.
The range of $s_{\rm old}$ extends from the uniform screen to the 84\% value of the TNG50 images.

\subsection{The Scatter of \texorpdfstring{$\log S$}{log S} at Fixed \texorpdfstring{$A_V$}{A\_V}}\label{app:fitsetup:scatter}

The scatter of $\log S$ at fixed $A_V$ is a test of the model, since the likelihood compares only the medians in bins of $A_V$.
We compare GSWLC with three model populations, adding first the UniverseMachine SFHs and then the galaxy-to-galaxy scatter of the birth-cloud column to galaxies with one SFH. We apply the same SED inference and catalog noise as in the data to all three.
At $A_V=0.2$--1, the SED inference and catalog noise alone account for 0.49--0.56 of the observed scatter. This fraction increases to 0.69--0.80 with the SFHs, and to 0.85--0.99 with the birth-cloud scatter.

%% file: tables/fitsetup.tex
\begin{deluxetable}{ll}
\tabletypesize{\footnotesize}
\tablewidth{\columnwidth}
\tablecaption{Settings of the Calibration of the Fiducial Model\label{tab:fitsetup}}
\tablehead{\colhead{Setting} & \colhead{Value}}
\startdata
\multicolumn{2}{c}{Data} \\
\hline
GSWLC galaxies & $\sim1.9\times10^5$ \\
GSWLC cuts & $\log{\rm sSFR}>-11$; $A_V>0$ \\
Young-to-old ratio & 2.27 \\
KC13 stacks & 22 \\
$W_{{\rm H}\alpha}$ of the stacks & 17.8--138.6\,\AA \\
Reddy slope $s_{\rm neb}$ & $2.070\pm0.088$ \\
$E_\star$ range of $s_{\rm neb}$ & $0<E_\star\le0.4$ \\
\hline
\multicolumn{2}{c}{Model samples} \\
\hline
KC13 SFH sequence & delayed-$\tau$, $\tau_{\rm SF}=1$\,Gyr \\
UniverseMachine galaxies & 1970 \\
UniverseMachine cuts & $M_\star>10^9\,{\rm M}_\odot$; $\log{\rm sSFR}>-11$ \\
$\log m_0$ at $z\sim0$ & uniform over $[-1.5,0.8]$ \\
\hline
\multicolumn{2}{c}{Likelihood and sampling} \\
\hline
$A_V$ bins at $z\sim0$ & 8 \\
Wavelengths of $S$ & 1500 and 5500\,\AA \\
Noise correlation & 0.5 \\
Noll fit range & 1250--10000\,\AA \\
Median $A_V$ at $z\sim1$ & within 0.5--2.3\,mag \\
Sampler & importance sampling, 20000 points \\
\enddata
\end{deluxetable}

%% file: appendix/G-fisher.tex
Here we describe the Fisher analysis of Section~\ref{sec:freefix}, which predicts the dust parameters that each data set constrains (Table~\ref{tab:freefix}), and the biases that arise when dust parameters are fixed.

\subsection{Setup of the Fisher Analysis}\label{app:fisher:setup}

We calculate the derivatives of the model observables by central finite differences for one mock galaxy, with a stellar mass of $10^{10}\,{\rm M}_\odot$ and a delayed-$\tau$ SFH with an age of 5\,Gyr and $\tau=3$\,Gyr.
The dust parameters are at the default values of Table~\ref{tab:params}, except for $m_0$, which is set such that $A_V=0.8$.
The free parameters are the seven dust parameters of Table~\ref{tab:freefix} and four SFH parameters, $\log M_\star$, log age, $\log\tau$, and $\log Z$, while $s_{\rm old}$ is fixed at 0.05.
The photometry consists of the \textit{GALEX} FUV and NUV, SDSS $ugriz$, and 2MASS $JHK_s$ bands in the rest frame, and the IR luminosity is the luminosity absorbed by the dust.
The Balmer lines are H$\alpha$ to H$\delta$, and the spectra, which we combine only with these lines, cover 1200--10000\,\AA.

We adopt errors of 5\% on the photometry in each band and 10\% on the IR luminosity, where the latter is motivated by the Monte Carlo comparison of Appendix~\ref{app:mc}.
The S/N is 10 per resolution element for the spectra and 20 for H$\beta$, and is scaled by the line fluxes for the other lines.
For the flux calibration of the spectra, we include a Legendre polynomial of degree 3, with a prior of standard deviation 0.03 on each coefficient.

Since the priors in a Fisher analysis are Gaussian, we represent each flat prior by a Gaussian with the same standard deviation, the flat range divided by $\sqrt{12}$.
We use the ranges of Table~\ref{tab:fitvalues}, with a flat prior also for $\beta_{\rm age}$, except for $\fC$ (0--1), $\eta$ (0--1.6), and $\log(\theta_{\rm bc}/m_{\rm bc})$, for which we use the range in $\log\theta_{\rm bc}$.
The prior is flat over $\log M_\star$, and Gaussian with a standard deviation of 0.5\,dex over log age, $\log\tau$, and $\log Z$.

With the Balmer lines, the likelihood is asymmetric in the birth-cloud column.
For $m_{\rm bc}$ and $\theta_{\rm bc}/m_{\rm bc}$, Table~\ref{tab:freefix} therefore lists the widths of the profile likelihood, in which the other parameters are refitted, for photometry with the Balmer lines and for the spectrum at $R=100$. These widths are larger than the Fisher widths by factors of 1.04--1.18.

\subsection{Dust Parameter Constraints and Biases}\label{app:fisher:biases}

Within the narrower prior ranges of Table~\ref{tab:params}, four of the ratios in bold in Table~\ref{tab:freefix} rise above 0.5, to 0.54--0.77.
Photometry with the Balmer lines then no longer constrains the two birth-cloud parameters, and the spectra no longer constrain $\theta_{\rm bc}/m_{\rm bc}$ at $R=100$ and $\theta_0/m_0$ at $R=1000$.

With photometry and the IR luminosity, the 16--84\% half-width of the $A_V$ posterior is 0.11\,mag for the Laplace dust model and 0.10\,mag for the modified Calzetti form. From photometry alone, the half-widths are 0.52\,mag and 0.43\,mag, respectively.
This comparison is only approximate, since $A_V$ in the modified Calzetti form includes only the diffuse dust.

To test the effect of fixing several parameters at once, we fit mock photometry of 150 galaxies with CIGALE \citep{Boquien_2019}, for all 64 combinations of free dust parameters in which $m_0$ is free.
The mock galaxies cover wide ranges of the dust parameters. They have the same dust model, SFH form, and infrared template as the fits, in which the SFH age and metallicity are fixed to their true values.
The bands are the \textit{GALEX} far-UV and near-UV, $ugriz$, $JHK_s$, and four \textit{Herschel} bands from 100 to 350\,$\mu$m. We repeat the fits without the \textit{GALEX} bands, without the \textit{Herschel} bands, and without both.
Table~\ref{tab:sfrbias} shows the offset of the fitted SFR for 11 of the combinations.
Its last row is for fits of the same mock galaxies with the modified Calzetti form, in which the reddening, slope, and bump amplitude are free.

\input{tables/sfrbias.tex}

We find that with the UV bands, the SFR is underestimated when only $m_0$ is free. Of the six other parameters, $\beta_{\rm age}$ reduces the offset the most.
When $m_0$, $\beta_{\rm age}$, and $\theta_0/m_0$ are free and the other four parameters are fixed to the default values, the average offset is about 0.01\,dex or less with and without the infrared data. No smaller set of free parameters has such a small average offset in both cases.
With $\eta$ fixed, the scatter with the infrared data is about twice the mean error, whereas the two agree when $\eta$ is also free.
When $\beta_{\rm age}$ and $\theta_0/m_0$ are free, fixing the birth-cloud parameters changes the average offset by only about 0.01\,dex or less, and leaving $\fC$ free instead of fixing it to 0.5 changes the scatter by at most 0.02\,dex.
Not every fixed value of $\fC$ is suitable. For example, the SFR from the UV to near-infrared photometry is underestimated by 0.21\,dex when we fix $\fC$ to 0.04, $m_{\rm bc}$ to 2.7, and $\theta_{\rm bc}/m_{\rm bc}$ to 0.7, and leave $m_0$, $\beta_{\rm age}$, $\theta_0/m_0$, and $\eta$ free.

Without the UV bands, the infrared data determine the SFR, and the average offset is at most 0.06\,dex for every combination.
From the optical to near-infrared bands alone, the photometry does not constrain the SFR. Its mean error is 0.26--0.30\,dex, similar to the standard deviation of the sSFRs of the mock galaxies (0.28\,dex).
The average offset of the SFR, $-0.08$ to $-0.30$\,dex, is less than or similar to this error for every combination of free parameters, and it is $-0.29$\,dex for the modified Calzetti form.
With the infrared data, the modified Calzetti form recovers the SFR as well as the Laplace dust model, whereas from the UV to near-infrared bands its average offset is $-0.27$\,dex. Without the infrared data, the offsets for the modified Calzetti form become more negative by 0.04--0.09\,dex when we allow lower reddening and stronger bumps. A key point to note here is that the mock galaxies follow the Laplace dust model, so this comparison shows the offset from fitting them with an empirical attenuation curve.

%% file: tables/sfrbias.tex
\begin{deluxetable*}{lcccccccccccc}
\tabletypesize{\footnotesize}
\tablecaption{Offset, Scatter, and Mean Error of the Fitted SFR (dex) with the Other Dust Parameters Fixed to the Default Values\label{tab:sfrbias}}
\tablehead{\colhead{} & \multicolumn{3}{c}{UV to far-infrared} & \multicolumn{3}{c}{UV to near-infrared} & \multicolumn{3}{c}{Optical to far-infrared} & \multicolumn{3}{c}{Optical to near-infrared} \\ \cmidrule(lr){2-4} \cmidrule(lr){5-7} \cmidrule(lr){8-10} \cmidrule(lr){11-13} \colhead{Free besides $m_0$} & \colhead{offset} & \colhead{scatter} & \colhead{error} & \colhead{offset} & \colhead{scatter} & \colhead{error} & \colhead{offset} & \colhead{scatter} & \colhead{error} & \colhead{offset} & \colhead{scatter} & \colhead{error}}
\startdata
none & $-0.20$ & 0.33 & 0.04 & $-0.40$ & 0.48 & 0.09 & 0.00 & 0.08 & 0.04 & $-0.21$ & 0.31 & 0.26 \\
$\beta_{\rm age}$ & $-0.01$ & 0.09 & 0.04 & $-0.07$ & 0.31 & 0.16 & $+0.01$ & 0.07 & 0.04 & $-0.11$ & 0.22 & 0.28 \\
$\theta_0/m_0$ & $-0.12$ & 0.27 & 0.04 & $-0.33$ & 0.46 & 0.13 & $+0.01$ & 0.07 & 0.04 & $-0.23$ & 0.31 & 0.27 \\
$m_{\rm bc}$ & $-0.20$ & 0.33 & 0.04 & $-0.42$ & 0.48 & 0.10 & 0.00 & 0.08 & 0.04 & $-0.24$ & 0.32 & 0.26 \\
$\theta_{\rm bc}/m_{\rm bc}$ & $-0.19$ & 0.33 & 0.04 & $-0.37$ & 0.48 & 0.09 & 0.00 & 0.08 & 0.04 & $-0.21$ & 0.31 & 0.26 \\
$\fC$ & $-0.22$ & 0.34 & 0.04 & $-0.41$ & 0.47 & 0.09 & $-0.01$ & 0.08 & 0.04 & $-0.26$ & 0.34 & 0.26 \\
$\eta$ & $-0.17$ & 0.29 & 0.04 & $-0.26$ & 0.46 & 0.12 & $-0.04$ & 0.07 & 0.07 & $-0.17$ & 0.28 & 0.27 \\[3pt]
$\beta_{\rm age}$, $\theta_0/m_0$ & $+0.01$ & 0.08 & 0.04 & 0.00 & 0.22 & 0.17 & $+0.01$ & 0.07 & 0.04 & $-0.13$ & 0.24 & 0.28 \\
$\beta_{\rm age}$, $\eta$ & $-0.01$ & 0.07 & 0.05 & $+0.02$ & 0.20 & 0.16 & $-0.01$ & 0.06 & 0.07 & $-0.08$ & 0.20 & 0.28 \\
$\beta_{\rm age}$, $\theta_0/m_0$, $\eta$ & $-0.02$ & 0.06 & 0.06 & $+0.03$ & 0.17 & 0.17 & $-0.02$ & 0.06 & 0.07 & $-0.11$ & 0.22 & 0.29 \\[3pt]
all others & $-0.02$ & 0.06 & 0.07 & $-0.06$ & 0.16 & 0.21 & $-0.03$ & 0.06 & 0.08 & $-0.15$ & 0.24 & 0.30 \\[3pt]
modified Calzetti form & $-0.03$ & 0.07 & 0.04 & $-0.27$ & 0.19 & 0.25 & $-0.02$ & 0.08 & 0.05 & $-0.29$ & 0.23 & 0.35 \\
\enddata
\end{deluxetable*}

%% file: appendix/H-populations.tex
Here we describe the sample definitions and data reductions behind the comparisons of Section~\ref{sec:populations}, and the fits to published attenuation curves of Section~\ref{sec:parlist}.

\subsection{Simulations of Galaxy Populations}\label{app:laws:sims}

\begin{figure*}[t]
\centering\includegraphics[width=\textwidth]{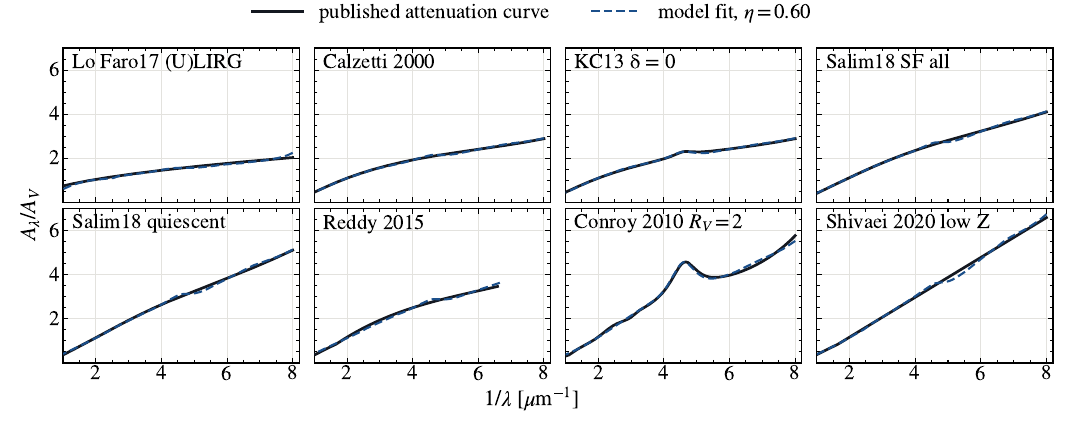}
\caption{Model fits to published attenuation curves, $A_\lambda/A_V$ against inverse wavelength, one per panel.
The solid lines are eight of the 36 published attenuation curves, chosen to include flat and steep shapes and weak and strong bumps, two of them from \citet{Salim_2018} \citep{Lofaro_2017,Calzetti_2000,Kriek_2013,Salim_2018,Reddy_2015,Conroy_2010c,Shivaei_2020}, and the dashed lines are the model fits at the default $\eta=0.6$.
}\label{fig:lit}
\end{figure*}

For the comparison of Section~\ref{sec:diversity}, we use the median attenuation curve of N18 at $z=0$ and the $\pm1\sigma$ range that we read from their Figure~9.
Both the median and the range are for the galaxies with a star formation rate of at least $1\,{\rm M}_\odot\,{\rm yr}^{-1}$ in a volume of the MUFASA simulation.
The $\pm1\sigma$ range has a narrow feature near 2800\,\AA. Between 2690 and 3000\,\AA, we therefore replace it with an interpolation to zero width at 3000\,\AA.

The model population has 1970 UniverseMachine galaxies with six sets of dust parameters each.
The UniverseMachine galaxies are those of Section~\ref{sec:sfh} with sSFRs above $10^{-11}\,{\rm yr}^{-1}$, since the N18 sample includes only galaxies that are forming stars.
We sample $m_0$, $\theta_0/m_0$, $m_{\rm bc}$, and $\theta_{\rm bc}/m_{\rm bc}$ uniformly in the logarithm, and $\beta_{\rm age}$ and $\eta$ uniformly, over the recommended ranges of Table~\ref{tab:params}.

When the SFHs and all six parameters vary, the 16--84\% range of the predicted $A_{1500}/A_{3000}$ is 1.32--2.45. When only the SFHs vary, the range is 1.61--1.82.
When only the SFHs and $m_0$ vary, the range of the predicted attenuation curves is nearly as wide as with all six parameters.
For $\eta=1$ and the other parameters sampled as above, the median predicted $A_{2175}/A_{3000}$ is 1.70, compared with 2.16 for a uniform screen of the same dust grains.

\subsection{Data for the IRX--\texorpdfstring{$\beta_{\rm UV}$}{beta\_UV} Comparison}\label{app:laws:irxb}

Here we describe the comparison with the three IRX--$\beta_{\rm UV}$ data sets of Section~\ref{sec:irxb}.
For the model galaxies, we measure $\beta_{\rm UV}$ from the \textit{GALEX} FUV and NUV fluxes for \citet{Takeuchi_2012}, whose NUV band includes the 2175\,\AA\ bump, and in the 12 bands of \citet{Heinis_2013}.
\citet{Bourne_2017} do not state the window of their $\beta_{\rm UV}$. For this data set, we therefore use the windows of \citet{Calzetti_1994}, which avoid the bump.
The model galaxies have UniverseMachine SFHs at the redshift of each data set. We select the tenth of the galaxies with the highest sSFRs at $z=0$ for \citet{Takeuchi_2012}, the galaxies with stellar masses above $10^{10}\,{\rm M}_\odot$ at $z=1$ for \citet{Bourne_2017}, and the galaxies with $u^*<26$ at $z=1.43$ for \citet{Heinis_2013}.
The model band spans the predictions for two distributions of $\log m_0$, a normal distribution with a width of 0.3\,dex about the default $m_0$ and a uniform distribution over $[-1.5, 0.8]$.

\subsection{Fits to Published Attenuation Curves}\label{app:laws:curves}

We fit each published attenuation curve by least squares in $A_\lambda/A_V$ on 140 logarithmically spaced wavelengths over 1250--10000\,\AA, or over the narrower range where the published form is defined.
In these fits, we use the WD01 MW dust grains and a constant SFH over 10\,Gyr, with $\eta=0.6$ and $\beta_{\rm age}=0.05$ fixed at the default values.
We vary $m_0$, $\theta_0/m_0$, $m_{\rm bc}$, and $\theta_{\rm bc}$ within the ranges of Table~\ref{tab:fitvalues} and $\fC$ from 0 to 1, and weight every wavelength equally.
The 36 attenuation curves are those of local galaxies \citep{Calzetti_1997b,Calzetti_2000,Leitherer_2002,Conroy_2010c,Wild_2007,Wild_2011a,Salim_2018,Battisti_2016,Battisti_2017,Battisti_2017b,Calzetti_2021,Belles_2023}, those of galaxies at higher redshift \citep{Battisti_2022,Buat_2012,Reddy_2015,Zeimann_2015,Shivaei_2020,Tress_2018,Lofaro_2017,Scoville_2015}, and parametric forms \citep{Charlot_2000,Kriek_2013,Salim_2018}.

The median rms is 0.05 in $A_\lambda/A_V$ (16--84\% range 0.035--0.065; maximum 0.10; Figure~\ref{fig:lit}).
Since the SFH is fixed, the fits test only whether the published shapes lie in the model range at $\eta=0.6$.